\documentclass[aps,prd,twocolumn,showpacs,showkeys,preprintnumbers,superscriptaddress,bibnotes,floatfix,longbibliography,nofootinbib]{revtex4-1}
\usepackage[margin=1in]{geometry}
\usepackage{amsmath}
\usepackage{amsfonts}
\usepackage{amssymb}
\usepackage{color}
\usepackage{graphicx}
\graphicspath{{figures/}}
\usepackage{fontawesome}
\usepackage{hyperref}
\hypersetup{
    colorlinks=true,
    linkcolor=blue,
    citecolor=blue,
    filecolor=magenta,
    urlcolor=blue
}
\usepackage{siunitx}
\usepackage{soul}
\usepackage{xcolor}

\newcommand{\gagg}{g_{a\gamma\gamma}}

\newcommand{\bpm}{\begin{pmatrix}}
\newcommand{\epm}{\end{pmatrix}}

\newcommand{\vsp}{v_{\star\perp}}
\newcommand{\vsl}{v_{\star\parallel}}

\begin{document}

\title{Radio Echoes of Axion Stars}

\author{Yitian Sun}
\email{yitian.sun@mcgill.ca}
\affiliation{Department of Physics \& Trottier Space Institute,
McGill University, Montr\'eal, Qu\'ebec H3A 2T8, Canada}

\author{Huangyu Xiao}
\affiliation{Theory Division, Fermi National Accelerator Laboratory, Batavia, IL 60510, USA}
\affiliation{Kavli Institute for Cosmological Physics, University of Chicago, Chicago, IL 60637, USA}
\affiliation{Department of Physics, Harvard University, Cambridge, MA 02138, USA
}
\affiliation{Physics Department, Boston University, Boston, MA 02215, USA
}

\author{Jae Hyeok Chang}
\affiliation{Theory Division, Fermi National Accelerator Laboratory, Batavia, IL 60510, USA}
\affiliation{Center for Theoretical Physics, Department of Physics and Astronomy,
Seoul National University, Seoul 08826, Korea}

\author{Katelin Schutz}
\affiliation{Department of Physics \& Trottier Space Institute,
McGill University, Montr\'eal, Qu\'ebec H3A 2T8, Canada}

\date{\today}

\begin{abstract}
\noindent Axion dark matter can be produced with large inhomogeneities in the early universe, resulting in a sizeable fraction of dark matter being bound into axion stars, which are stable self-gravitating field configurations that are expected to largely survive in the Galaxy to the present day. These axion stars could be detected in the solar neighborhood by observing their ``echoes'' of the Sun and other bright radio sources, whose emission can stimulate axion decay into two nearly back-to-back, monochromatic photons. Because axion stars have a low internal velocity dispersion compared to virialized dark matter in the halo, the echoes are correspondingly collimated. The resulting observational signature is a narrow-band radio transient near the antisolar direction, lasting for several hours as the Earth crosses the echo region. Since the signal is dominated by the nearest observable axion star within a few hundred AU, the signal strength is set by chance. Wide-field drift scan telescopes like CHIME and CHORD sample a large phase space and are competitive when axion stars are rare. Assuming 10 years of observation, the SKA can potentially extend the sensitivity, reaching $g_{a\gamma\gamma}\sim10^{-12}~\mathrm{GeV}^{-1}$ at $m_a\sim\mu$eV in $0.1\%$ of realizations of the local axion star population.~\href{https://github.com/yitiansun/axion-star-echo}{\faGithub}
\end{abstract}

\maketitle

\section{Introduction}

Axions are one of the most well-studied extensions of the Standard Model of particle physics. They can provide a compelling solution to the strong-$CP$ problem~\cite{Peccei:1977hh,Peccei:1977ur,Weinberg:1977ma,Wilczek:1977pj}, are ubiquitous in certain string theoretic constructions~\cite{Svrcek:2006yi,Arvanitaki:2009fg,Demirtas:2018akl}, and can comprise some or all of the dark matter~\cite{Preskill:1982cy,Abbott:1982af,Dine:1982ah}, among other motivations. {An axion $a$} can interact with photons via the Lagrangian, 
\begin{equation}
\mathcal{L} \supset \frac{1}{2}\partial_{\mu}a\partial^{\mu}a-\frac{1}{2}m_{a}^{2}a^{2}-\frac{g_{a\gamma\gamma}}{4} aF_{\mu\nu}\tilde{F}^{\mu\nu}, \label{eq:lagrangian}
\end{equation}
where {$m_a$ is the axion mass,} $\tilde{F}^{\mu\nu} = \frac{1}{2}\varepsilon^{\mu\nu\alpha\beta} F_{\alpha\beta}$ is the dual of the electromagnetic field strength $F^{\mu\nu}$, and where $g_{a\gamma\gamma}$ is a coupling that is related to the axion mass in a model-dependent way. Axions that solve the strong-$CP$ problem typically have $g_{a\gamma\gamma}\sim\alpha/(2\pi f_a)$~\cite{Kim:1979if,Shifman:1979if,Zhitnitsky:1980tq,Dine:1981rt,GrillidiCortona:2015jxo}, {where $\alpha$ is the fine-structure constant and $f_a$ is the axion decay constant. Axion-like particles}, which interact via the same operator, have a less-constrained relationship between their mass and coupling~\cite{Jaeckel:2010ni,Arias:2012az,Graham:2015ouw,Irastorza:2018dyq}. 
 
\begin{figure*}[ht!]
    \centering
    \includegraphics[width=0.6\linewidth]{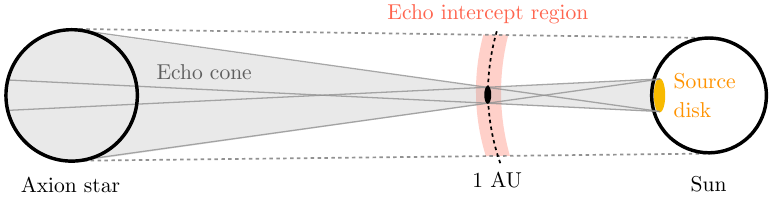}
    \caption{\textbf{Axion star echoes of the Sun}, assuming no relative motion or velocity dispersion in the axion star. The black dot represents a telescope dish on Earth. Due to the exact ``reflection'' of the echo photons, only the portion of the Sun within the echo cone, i.e. the source disk, contributes to the echo flux observed by the telescope. The tube formed by the Sun and the axion star intersects the 1~AU sphere around the Sun to form the echo intercept region. The axion echo is observable while Earth passes through this region.    }
    \label{fig:sun-echo-simple}
\end{figure*}

Axion dark matter substructures generically form in situations where the early universe has large inhomogeneities in the axion field. One salient example is the QCD axion produced via the standard misalignment mechanism in a scenario where the global Peccei-Quinn symmetry is broken after inflation~\cite{Kolb:1993zz,Kolb:1995bu,Eggemeier:2019khm,Xiao:2021nkb}. Other examples include large initial misalignment angles~\cite{Turner:1985si,Strobl:1994wk,Co:2018mho,Takahashi:2019pqf,Arvanitaki:2019rax,Huang:2020etx}, mechanisms that produce axion kinetic energy~\cite{Hiramatsu:2010yn,Hiramatsu:2012sc,Kawasaki:2014sqa,Co:2017mop,Harigaya:2018ooc,Baratella:2018pxi,Co:2019jts,Harigaya:2019qnl,Co:2020dya,Eroncel:2022vjg,Redi:2022llj,Harigaya:2022pjd,Gorghetto:2022ikz,Eroncel:2024rpe,Eroncel:2025qlk,Bodas:2025eca}, and trapped misalignment~\cite{Higaki:2016yqk,Hook:2019hdk,DiLuzio:2021gos,Jeong:2022kdr,Papageorgiou:2022prc,DiLuzio:2024fyt}, while nonstandard thermal histories can produce axion substructure even for QCD axions with pre-inflationary Peccei-Quinn symmetry breaking~\cite{Nelson:2018via,Hardy:2026mkp}. Once the axion field begins to oscillate, these inhomogeneities translate into large density fluctuations that collapse into virialized minihalos.

A significant fraction of axion dark matter can be in the form of axion stars~\cite{Chang:2024fol,Fox:2023xgx}, which are field configurations where the force of gravity is balanced by axion kinetic pressure. Axion stars can form through gravitational condensation inside minihalos and have representative masses $\lesssim10^{-11}\,M_\odot$ and radii $\sim R_\odot$. While axion stars are expected to survive stellar and tidal encounters in the solar neighborhood~\cite{Kavanagh:2020gcy,Shen:2022ltx,DSouza:2024flu,DSouza:2024uud}, an $\mathcal{O}(1)$ fraction of minihalos is tidally disrupted~\cite{Eggemeier:2022hqa,OHare:2023rtm,OHare:2025jpr}, so the local dark matter retains substructure in both position and velocity space. By exploiting the presence of this substructure, astrophysical observations and terrestrial experiments could provide complementary pathways to discovering axion dark matter and probing its local phase space distribution~\cite{Bai:2021nrs,Prabhu:2020pzm,Fox:2023xgx,Chang:2024fol,Di:2024tlz,Fox:2025tqa,Acuna:2025zbx,Chang:2026zpo}.

The Lagrangian in Eq.~\eqref{eq:lagrangian} implies that axions can decay to a pair of photons with $\omega = m_a/2$. Their spontaneous decay lifetime has to be much longer than the age of the universe for axions to be a viable dark matter candidate. However, the \emph{stimulated} decay rate can be Bose-enhanced by an ambient radiation background with $\omega \sim m_a/2$~\cite{Arza:2018dcy, Caputo:2018vmy}. One photon is emitted along the same direction as the stimulating radiation, while the other photon is emitted along the opposite direction (to conserve energy and momentum), producing a monochromatic ``echo'' image of the source. Natural radiation sources such as the extragalactic radio background~\cite{Caputo:2018vmy}, radio galaxies~\cite{Ghosh:2020hgd}, supernova remnants~\cite{Buen-Abad:2021qvj,Sun:2021oqp,Yang:2025yvh,Sun:2023gic}, Galactic synchrotron emission~\cite{Sun:2023gic}, and pulsars~\cite{Todarello:2023xuf} produce relatively stationary counterimages from axions integrated along a $\sim$kiloparsec-deep column, which are therefore insensitive to AU-scale substructure~\cite{Sun:2023gic}. Meanwhile, echoes of terrestrial radiation~\cite{Arza:2019nta,Arza:2022dng,Arza:2023rcs} are highly sensitive to the local distribution of axions. If much of the local dark matter is bound in axion stars, a collimated beam emitted from Earth is unlikely to encounter one within $\lesssim100\,$AU. 

In this work, we use the Sun, the brightest radio source in the sky, as the source of stimulating radiation. For diffuse axion dark matter, the Sun is a poor source despite its high local flux. The echo photon inherits the transverse momentum of the decaying axion, so the $\sim10^{-3}$ velocity dispersion of virialized dark matter implies that echoes from beyond $\sim10^3\,$AU are displaced by more than the Earth–Sun distance and mostly miss the Earth. The effective dark matter column for a solar axion echo is thus only $\sim10^3\,$AU deep (compared to $\sim$kpc for distant sources), and the resulting echo image is spread across much of the sky, rendering it difficult to observe. Axion stars, on the other hand, are coherent clusters of axions with little internal velocity dispersion. Their echo photons inherit the bulk transverse momentum of the axion star and therefore stay collimated. An axion star at the right place with the right velocity can therefore produce an observable echo near the antisolar direction. The signal takes the form of a narrow spectral line with the arcsecond-scale angular size of the star, lasting for the few hours that Earth spends in the echo intercept region (shown in Fig.~\ref{fig:sun-echo-simple}). Because the signal is dominated by the single nearest observable axion star, its strength varies by orders of magnitude between realizations of the local axion star population. A null result constrains $\gagg$ only weakly, since it may simply reflect the absence of a suitably placed star, whereas a favorable configuration could allow for axions to be discovered at much smaller couplings.

The rest of this work is organized as follows. In Sec.~\ref{sec:axion-star}, we discuss general properties of axion stars and their predicted abundance in post-inflationary scenarios. In Sec.~\ref{sec:axion-star-echo}, we derive the echo geometry and flux for the Sun and characterize the impact of the bulk motion and internal velocity dispersion of the axion stars. In Sec.~\ref{sec:discovery}, we study the phase space distribution of axion stars and forecast the sensitivity of SKA, CHIME, and CHORD to axion star echoes, while also characterizing the general scaling of the sensitivity. In Sec.~\ref{sec:distant-sources}, we consider the echoes of distant sources like Cas~A and Cyg~A and compute their expected signal. Finally, in Sec.~\ref{sec:discussion}, we expand on additional effects that may further improve the discovery prospects, and we conclude in Sec.~\ref{sec:conclusion}.

\section{Axion stars}
\label{sec:axion-star}

There are two branches of axion stars: the dilute branch and the dense branch \cite{Eby:2019ntd,Levkov:2016rkk,Eby:2016cnq,Helfer:2016ljl,Chavanis:2017loo,Zhang:2018slz}. The latter is cosmologically unstable and rapidly decays into relativistic axions due to the large quartic coupling. In this work, we focus on the dilute branch, where axion stars are stable, and the attractive self-interaction can be ignored. The average amplitude of axion oscillation $a_0$ is fixed by the mean density of the star, since for non-relativistic axions the energy density $\rho_\star$ is dominated by the oscillating mass term, $\rho_\star \sim M_\star/R_\star^3 \approx m_a^2 a_0^2/2$, where $R_\star$ and $M_\star$ are the axion star radius and mass, respectively. At the same time, the total energy of a self-gravitating axion star is approximately $-{G M_\star^2}/{R_\star}+{a_0^2 R_\star}/{2}$, where $G$ is Newton's gravitational constant. Specifically, the second term arises by integrating the axion kinetic energy density over the star, $\int d^3r \,(\nabla a_0)^2/2$. Combining these two to eliminate the field amplitude $a_0$, and minimizing the axion star energy, one can obtain a mass-radius relation~\cite{Chang:2024fol},
\begin{equation}
    R_\star\approx \frac{9.9M_{\rm pl}^2}{M_\star m_a^2} \approx 2.6\times10^5~{\rm km}\, \left(\frac{10^{-12}M_{\odot}}{M_\star}\right) \left(\frac{\mu\text{eV}}{m_a}\right)^2 , 
\label{eq:MR}
\end{equation}
where $M_{\rm pl}=G^{-1/2}$ is the Planck mass. Eq.~\eqref{eq:MR} holds for $M_\star$ well below the critical mass $M_\star^{\rm max}\sim 10\,M_{\rm pl}f_a/m_a$, above which the attractive self-interaction destabilizes the star~\cite{Chavanis:2011zi,Eby:2016cnq,Visinelli:2017ooc}. For the QCD axion, this condition is easily satisfied for the masses considered in this work. For ALPs, we treat $f_a$ as independent of $\gagg$ (the two are related by a model-dependent coefficient) and assume it is large enough that $M_\star\ll M_\star^{\rm max}$. Given the scalings in Eq.~\eqref{eq:MR}, all properties of a dilute axion star are uniquely determined by $M_\star$ and $m_a$, and heavier axion stars are smaller and more compact.

The evolution of axion stars in the late universe is highly nonlinear, which makes it challenging to make realistic predictions of their final mass today. However, the initial mass of axion stars is better understood via their formation and growth rate in axion miniclusters around the time of matter-radiation equality~\cite{Chang:2024fol}. For axion models with temperature-dependent masses, such as the QCD axion, the axion star mass function is initially peaked at
\begin{equation}
M_{\star,\textrm{peak}} \approx 3.7\times10^{-13}\,M_\odot
\left(\frac{m_a}{\mu\textrm{eV}}\right)^{-1.1}.
\label{eq:qcd}
\end{equation}
For the QCD axion, the zero-temperature mass and decay constant are inversely related, $m_a \simeq 5.7~\mu\mathrm{eV}\left(10^{12}~\mathrm{GeV}/f_a\right)$~\cite{GrillidiCortona:2015jxo}, so the relic abundance is a function of the axion mass alone. In the post-inflationary scenario, the precise value of the mass that sets the observed relic abundance is still an open question (primarily owing to the difficulty of determining the emission spectrum of the axion string network from simulations~\cite{Klaer:2017ond,Gorghetto:2020qws,Buschmann:2021sdq,Saikawa:2024bta,Benabou:2024msj}), but the preferred values are in the range $m_a\sim 10^{-5}\text{--}10^{-3}~\mathrm{eV}$. On the other hand, the peak mass for axion stars with a temperature-independent axion mass is
\begin{equation}
M_{\star,\textrm{peak}} \approx 2.2\times10^{-14}\,M_\odot
\left(\frac{m_a}{\mu\textrm{eV}}\right)^{-1.5}.
\label{eq:MstarALP}
\end{equation}
Note that axion stars can undergo further growth through the mergers of axion minihalos \cite{Du:2023jxh}. The competing effect of mass loss is negligible by comparison because the internal density of axion stars is so high that they are expected to survive stellar and tidal encounters largely intact~\cite{Kavanagh:2020gcy,Shen:2022ltx,DSouza:2024flu,DSouza:2024uud}. This makes the above axion star mass estimates a lower bound on the typical axion star mass today. For simplicity, we assume the axion star mass distribution is a delta function at the peak mass.

\begin{figure}[ht!]
    \centering
    \includegraphics[width=\linewidth]{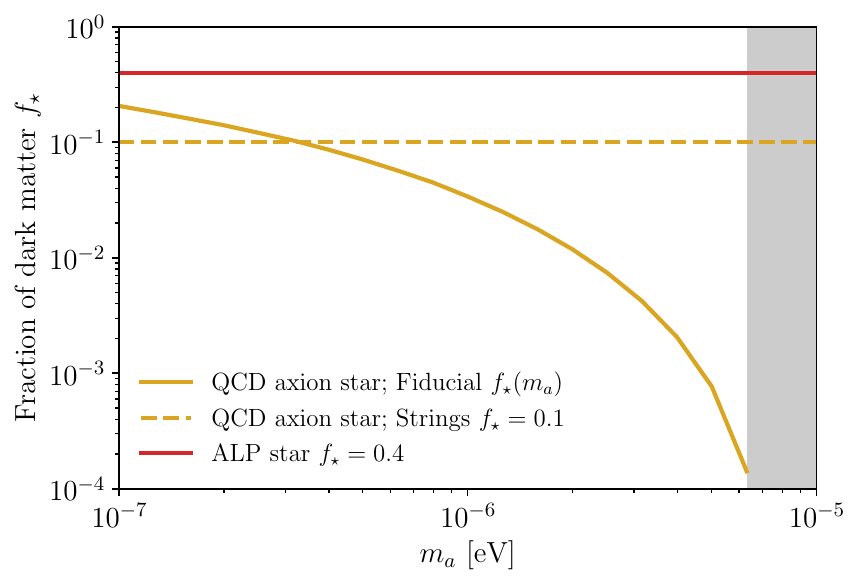}
    \caption{\textbf{Mass fraction of axion stars.} The solid gold line shows the fraction of dark matter in QCD axion stars formed around matter-radiation equality, with no expected axion stars in the gray region~\cite{Chang:2024fol}. The dashed line shows the benchmark $f_\star=0.1$ motivated by simulations including the axion string network~\cite{Gorghetto:2024vnp}, and the red line shows the ALP star fraction $f_\star=0.4$.}
    \label{fig:fstar}
\end{figure}

In this work, we assume that axions constitute the entire local dark matter abundance of $\rho_\text{DM}=0.46~$GeV/cm$^3$ \cite{Sivertsson:2017rkp,10.1093/mnras/staa1128}, a fraction $f_\star$ of which is in axion stars. For ALPs, we take $f_\star=0.4$, consistent with the calculation in Ref.~\cite{Chang:2024fol} that $f_\star\approx0.4$ independently of $m_a$ in the post-inflationary scenario.

For the QCD axion, $f_\star$ depends on the axion mass and on the relevance of the axion string network as we discuss below. The temperature-dependent mass delays the onset of oscillation, so that minihalos are heavier and less dense, resulting in a slower condensation of axion stars around matter-radiation equality~\cite{Chang:2024fol}. As a result, $f_\star$ falls steeply with $m_a$ as shown in Fig.~\ref{fig:fstar}, and essentially no axion stars are expected to form above $m_a\approx6~\mu$eV. We adopt this $f_\star(m_a)$ as the fiducial QCD axion star fraction. Recent studies of axion string dynamics, however, reveal that the relevant axion self-interactions in this scenario can transfer power from large-scale modes to smaller scales by upscattering axions to higher momenta, thus generating small-scale inhomogeneities and yielding an increased axion star formation rate~\cite{Gorghetto:2024vnp}. To account for these effects, we also consider $f_\star=0.1$, taken conservatively from Fig.~3 of Ref.~\cite{Gorghetto:2024vnp}. 

Axion stars can also form in pre-inflationary scenarios, where mechanisms like kinetic misalignment can produce the inhomogeneous axion fields required to form axion stars~\cite{Eroncel:2022efc}. Recently, the axion star formation rate was also studied in pre-inflationary scenarios with early matter domination~\cite{Hardy:2026mkp}. Since the axion star fraction is less established in these cases, our results should not be directly applied to the pre-inflationary scenario.

\section{Axion star echo}
\label{sec:axion-star-echo}

Axions can spontaneously decay into pairs of photons. In high axion density regions, the photons produced by these decays can further stimulate the decays of nearby axions, potentially leading to an exponential growth in the photon occupation number and a rapid depletion of axions~\cite{Alonso-Alvarez:2019ssa, Hertzberg:2018zte, Carenza:2019vzg}. Since we consider axion stars, which form a coherent and locally condensed state, one might expect that it is possible to excite this kind of runaway. However, for the couplings we consider, we find that the solar photon flux passing through the axion star far exceeds the photon density generated internally by axion decays, so the stimulating bath is dominated by the external source rather than by feedback within the star. We therefore neglect the self-stimulated contribution in what follows.  

The integrated axion echo flux from a volume of stationary axions can be expressed as an integral along the direction of stimulating radiation~\cite{Ghosh:2020hgd}, 
\begin{equation} \label{eq:Se}
    S_e=\frac{\gagg^2}{16}S_{s,\nu}\int \rho \,dx,
\end{equation}
where $S_e$ is the total echo flux integrated over frequencies, $S_{s,\nu}$ is the specific flux density of the stimulating rays, assumed to be constant throughout the axion volume, $\rho$ is the local axion density, and $x$ is the length of the dark matter column traversed by the stimulating rays.

In a volume of axions that is stationary with respect to the source of stimulating photons (neglecting the internal quantum velocity dispersion that is discussed further in Sec.~\ref{sec:blurring}), the echo photon is perfectly anti-aligned with the stimulating photon. In this case, light rays originating from a point source would produce echo photons that would be perfectly focused back towards the source, as illustrated in Fig.~\ref{fig:sun-echo-simple}. As a consequence of momentum conservation, such focusing does not occur if the decaying axions have a velocity dispersion or bulk motion with respect to the source. For instance, if the source of stimulating photons is infinitely far away, then virialized axion dark matter in the Milky Way would produce echo photons with an opening angle of $\sim \sigma_v\sim 10^{-3}$, where $\sigma_v$ is the axion velocity dispersion~\cite{Ghosh:2020hgd}. For a nearby source of stimulating radiation, this blurring is amplified by the long lever arm between the axions and the source, so the area of the blurred image is further enhanced by a factor of $(x_{ds}/x_s)^2$, where $x_{ds}$ is the source-axion distance, and $x_{s}$ is the distance from the source to the observer \cite{Sun:2021oqp}. For even closer sources, the received echo flux may be strongly suppressed relative to the case where the axions had no dispersion. This is why dark matter axion echoes produced by the Sun are so weakened by the dark matter velocity dispersion, despite the fact that the Sun is the brightest radio source in the sky (as viewed from Earth). For a more detailed discussion of these effects, we refer the reader to Refs.~\cite{Sun:2021oqp,Sun:2023gic}.

In contrast to diffuse, virialized axion dark matter, axion stars have a very small internal velocity dispersion, allowing nearby sources to produce relatively focused, strong echo images. Axion star echoes of the Sun can therefore be concentrated and bright. In the subsections below, we consider the axion star echo geometry of a nearby source with the Sun in mind. We start by considering the simplified, unphysical situation of a perfectly coherent axion star and observer that are both stationary relative to the Sun. We progressively add the relevant complicating effects of relative motion and internal velocity dispersion in the subsections that follow. Other sources of stimulating radiation, such as radio galaxies and supernova remnants, have a simplified echo geometry because of their large distance. We treat them separately in Sec.~\ref{sec:distant-sources}. Throughout, $x_a$ denotes the distance from the Earth to object $a$ and $x_{ab}$ denotes the distance between objects $a$ and $b$, with subscripts $s$ (source), $\odot$ (Sun), $\oplus$ (Earth), and $\star$ (axion star).

\subsection{Solar echo from a stationary axion star}

The angular size of the Sun as viewed from Earth is about half a degree, making it well resolved. Because axion stars are also spatially extended, acting effectively as ``reflectors'' of solar radiation, they are able to resolve the Sun even at large distances. Therefore, only the portion of the Sun within the \emph{echo cone} is relevant for observations of axion star echoes on Earth, as illustrated in Fig.~\ref{fig:sun-echo-simple} for the simplest (unphysical) case without any relative motion or velocity dispersion. In this example configuration, the radio rays emitted near the solar limb can encounter the axion star, but the echo photons will miss the telescope. We refer to the portion of the source that is able to stimulate decays visible from a given location as the \emph{source disk}. 

The echo rays leaving the axion star form a narrow tube, and we call its intersection with the 1~AU sphere centered on the Sun the \emph{echo intercept region}. Because the axion star is much farther from the Sun than the Earth is, this region is an approximately circular patch of radius $\simeq R_\odot$, and it is determined entirely by the position and velocity of the star, independent of where the Earth happens to be. The Earth receives an echo only when it passes through this patch, so we additionally define the \emph{echo arc} as the intersection of the echo intercept region with the Earth's orbit. Observability is equivalent to the Earth lying within the echo arc at the time of observation. For most of the axion star phase space, there is no echo arc. For instance, in the limit where there is no relative Sun-axion star motion, a star whose echo intercept region lies well off the ecliptic plane produces no observable signal, even though its echo does intersect the 1~AU sphere. 

If everything is stationary, the echoes move directly back towards the direction where the stimulating radiation was originally emitted. We can thus straightforwardly adapt Eq.~\eqref{eq:Se} to account for the flux per unit solid angle in the echo cone to calculate the observed flux
\begin{equation}
    S_e=\frac{\gagg^2}{16}\int d^2\hat n\,dx\,\,I_{s,\nu}(\hat n)\rho_\star(\hat n, x),
\end{equation}
where $\hat n$ is the unit direction from the telescope to the axion star, $x$ is the line-of-sight distance from the telescope along the $\hat n$ direction, $I_{s,\nu}(\hat n)$ is the specific intensity of the source, and $\rho_\star$ is the internal axion star density. Here we have taken the telescope to be small enough so that the flux is approximately uniform across the collecting area, and we have assumed that the telescope is pointing at an axion star with a very small angular extent so that any cosine factors are approximately one. This expression can be further simplified if we take the source disk to be much smaller than the full extent of the Sun, in which case the relevant intensity of stimulating radiation is approximately uniform. As discussed below, the typical distance to the closest axion star with a visible echo is $\gtrsim 300$~AU, making the angular size of the echo cone much smaller than the full extent of the Sun. Therefore, taking the average intensity over the source disk to be $\overline{I_{s,\nu}}$, the integral reduces to 
\begin{equation} \label{eq:Se-integrated}
    S_e\approx\frac{\gagg^2}{16}\overline{I_{s,\nu}}\int d^2\hat n\,dx\,\rho_\star\approx\frac{\gagg^2}{16}\frac{\overline{I_{s,\nu}}M_\star}{x_\star^2},
\end{equation}
where $x_\star$ is the distance from the telescope to the axion star.

From this expression, we can see that as long as the source disk is much smaller than the Sun, the echo flux goes as $\sim 1/x_\star^2$, since the intensity is independent of distance. The active Sun can have a specific flux as large as $S_{\odot,\nu}=10^8~$Jy at radio frequencies, yielding an echo flux of 
\begin{equation}
\begin{aligned}
    S_e=&~27~\mu\text{Jy\,kHz}~\left(\frac{\gagg}{10^{-12}~\text{GeV}^{-1}}\right)^2\left(\frac{\overline{I_{\odot,\nu}}}{10^8~\text{Jy}/\Omega_\odot}\right)\\
    &\left(\frac{M_\star}{10^{-12}~M_\odot}\right)\left(\frac{x_\star}{100~\text{AU}}\right)^{-2}.
\end{aligned}
\end{equation}
where $\Omega_\odot=6.8\times10^{-5}$~sr is the solid angle of the Sun. At fixed $\overline{I_{s,\nu}}$, the frequency-integrated echo flux is proportional to $M_\star$, since the stimulated decay rate per axion is independent of $m_a$, while each decay carries energy $m_a/2$. Given the scalings of the axion star masses in Eqs.~\eqref{eq:qcd} and~\eqref{eq:MstarALP}, we find that lower-mass axions generally yield brighter decay echoes per axion star (though such stars are correspondingly rarer), modulo the frequency dependence of the solar spectrum $\overline{I_{\odot,\nu}}$.

\begin{figure*}[ht!]
    \centering
\includegraphics[width=0.7\textwidth]{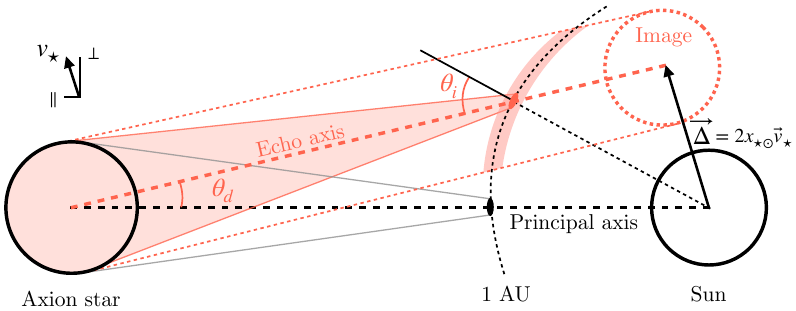}
    \caption{\textbf{Axion star echo geometry including the effects of motion.} Due to motion, the echoed rays converge at a location that is shifted from the Sun by $\vec\Delta=2x_{\star \odot}\vec v_\star$. The echo intercept on the 1~AU sphere shifts in the same direction, and the axion star is only observable away from the principal axis.
    }
    \label{fig:motion}
\end{figure*}

While Eq.~\eqref{eq:Se-integrated} holds for typical parameters, we do encounter cases in the parameter space where the angular size of the axion star $\theta_\star=2R_\star/x_\star$ exceeds the synthesized beam, the angular size of the Sun, or even the field of view (FOV). In the first case where the image is resolved, we take the signal-to-noise ratio to be degraded by $\sqrt{N_\text{pix}}$, where $N_\text{pix}$ is the number of independent resolution elements occupied by the echo image. In the latter two cases, we take only the part of the axion star that stays within the FOV and the angular extent of the Sun. Note that in such cases, the echo flux no longer grows as $1/x_\star^2$ but stays roughly constant. We account for these effects in the numerical estimates of Sec.~\ref{sec:discovery}.

\subsection{Motion relative to the Sun}
\label{sec:motion}

We now incorporate the complicating effects of relative motion between the source (again, focusing on the Sun), the axion star, and the telescope. Positioning ourselves in the solar frame, and assuming that the axion stars virialize in the Milky Way halo, their velocities are characterized by a bulk component of $\sim220~$km/s with a dispersion of $\sim116~$km/s~\cite{2019ApJ...874....3N}. The echo intercept region drifts much more slowly than the Earth in the solar frame. The axion star producing the echo sits at a typical distance to the source $x_{\star s}\gtrsim300$~AU (as we show in Sec.~\ref{sec:discovery}), so due to this long lever arm the intercept region moves at only $\sim(1\,\mathrm{AU}/x_{\star s})\,v_{\star\perp}\approx2~\mathrm{km/s}$ for $x_{\star s}=100$~AU and $v_{\star\perp}\approx220~\mathrm{km/s}$, the star's velocity relative to the Sun perpendicular to the Sun--star axis, compared to the Earth's orbital speed of 29.8~km/s. The visible period of an axion star echo is therefore best thought of as the Earth entering and leaving an essentially static echo intercept region with radius $R_e$
\begin{equation} \label{eq:Re}
    R_e = R_s\,\frac{x_\star}{x_{\star s}} + R_\star\,\frac{x_s}{x_{\star s}},
\end{equation}
where $x_\star$ and $x_s$ are the distance from Earth to the axion star and the source, and $x_{\star s}$ is the distance between the axion star and the source (see Fig.~\ref{fig:sun-echo-simple}). The echo intercept radius $R_e$ is well approximated by $R_s=R_\odot$ since typically $x_{\star s}\gg x_s$, and the axion star radius $R_\star$ is of similar size to the Sun. This implies that our expected signal is a transient of approximate time scale
\begin{equation}
    t_\text{echo}\sim\frac{ R_\odot}{v_\oplus}\approx6.5~\text{hours}.
\end{equation}

Fig.~\ref{fig:motion} depicts the echo geometry with the Sun as the source of stimulating radiation and accounting for axion star motion, which can be decomposed into parallel and perpendicular velocity components, $\vsl$ and $\vsp$, with respect to the principal axis connecting the axion star and the Sun. In general, the echo axis deviates from the principal axis by an angle
\begin{equation} \label{eq:theta-d}
    \theta_d\approx 2\vsp,
\end{equation}
which is around $10^{-3}~$rad for a typical axion star that is virialized in the Milky Way. This is due to the nonzero transverse momentum carried by the decaying axion in the solar frame. Since the forward outgoing photon must be in the same state as the incoming photon stimulating the decay, the backward outgoing photon must carry the axion's transverse momentum. A nonzero $\theta_d$ means the axion star is observed not along the Earth-Sun line, but offset by an angle $\theta_i$ such that
\begin{equation} \label{eq:sin-theta-i}
\sin\theta_i=\sin\theta_d\frac{x_{\star s}}{x_s}\approx\frac{2\vsp x_{\star s}}{x_s}.
\end{equation}
For axion stars that are sufficiently far away ($\gtrsim1/(2\vsp)$ AU), this implies that an echo intercept will not exist because the echo will not come within 1~AU of the Sun. We consider this effect in detail when evaluating the total observable phase space in Sec.~\ref{sec:discovery}.

The deflection of echo rays has a clean description in terms of a shifted image. In the axion's rest frame, momentum conservation forces every echo photon to exactly retrace the path of its stimulating photon. The only effect of motion is therefore a shifted, retarded image during the photon time of flight, over which the Earth-Sun system has moved a distance $-2x_{\star s}\vec v_\star$. With this insight in mind, we can transform back and continue the discussion in the solar frame (since $v_\star\ll1$, the change of frame is Galilean to leading order). The echo of every point $P$ on the solar disk converges onto the retarded image at $P+\vec\Delta$, where
\begin{equation} \label{eq:shifted-image}
    \vec\Delta = 2x_{\star s}\vec v_\star,
\end{equation}
i.e. the Sun is echoed back as a rigidly translated image. The transverse part of $\vec\Delta$ reproduces the deflection angle $\theta_d\approx2\vsp$, while the radial part displaces the image along the line of sight. This does not affect the echo flux, since the surface brightness is independent of distance, but it does change the apparent solid angle of the image, which we account for in Sec.~\ref{sec:phase-space}. In summary, the main impact of relative motion is to move the patch of the Sun whose echo hits the telescope by $-\vec\Delta_\perp$ across the solar disk. Therefore, whenever the axion star's position and velocity allow such a patch to exist on the solar disk, we can still apply Eq.~\eqref{eq:Se-integrated}, with $\overline{I_{s,\nu}}$ now evaluated at the displaced patch.

We note briefly that the Earth's shadow does not pose a problem for the echo signal. This is because the round-trip photon time of flight for an axion star at $100$~AU is $\sim200~\text{AU}/c\approx28$~h, more than enough for the Earth to move out of its own shadow by the time the echo returns. Accounting for relative motion between the Earth, Sun, and axion star, there is only a negligible fraction of phase space where the axion star motion is so highly coordinated with the Earth's motion that the Earth shadow of the stimulating radiation prevents an echo at the corresponding location of the Earth during the photon time of flight. It is therefore safe to ignore this very finely tuned possible configuration in our analysis.

\subsection{Blurring from velocity dispersion}
\label{sec:blurring}

Relative to a virialized continuum of axion dark matter, axion stars produce relatively coherent echoes from stimulated decay because the axions within the star have a very small velocity dispersion. However, because the axion star is of finite size, the uncertainty principle compels a certain amount of velocity uncertainty in individual axions. The magnitude of this dispersion can be estimated to be $\sigma_{v\star}\sim \sqrt{G M_\star/R_\star} \lesssim10^{-9}$ for the parameters considered in this work \cite{Eggemeier:2019jsu}. This means that, in the case where the axion star is motionless relative to the Sun, the echoed rays would all deviate from their ideal direction (back to the Sun) by around $2\sigma_{v\star}$, all in random directions.

Due to the deflection caused by internal velocity dispersion, one might worry that a significant fraction of the echo signal will not converge on the location of the telescope, which is effectively point-like on astrophysical scales.
\begin{figure}
    \centering
\includegraphics[width=\linewidth]{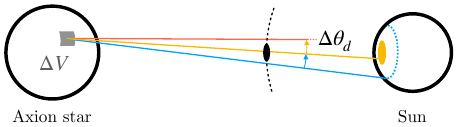}
    \caption{\textbf{Compensated deflection.} Due to internal axion velocities, the echo photon produced in a volume element $\Delta V$ that was produced by stimulating photons following the yellow line can be deflected by $\Delta\theta_d$ (red line) and miss the telescope. The loss of this photon, however, can be compensated by a similar deflected echo photon due to stimulating photons following the blue line. This new source region (blue dotted circle) is slightly extended compared to the original source disk, but is still much smaller than the size of the Sun.}
    \label{fig:compensation}
\end{figure}
However, as shown in Fig.~\ref{fig:compensation}, for each echo ray deviating from its ideal path by $\Delta\theta_d$ and missing the telescope, there is another compensating echo ray whose ingoing, stimulating ray is shifted by $\Delta\theta_d$ in the other direction. In the idealized scenario, this compensating echo would \emph{not} have arrived at the telescope. The radiation that stimulates the compensating echo does not come from the same point on the Sun as in the idealized scenario, but perhaps from outside the original source disk. Seen from Earth, the angular displacement of this new source point on the Sun is
\begin{equation}
    \Delta\theta_s=\frac{x_{\star s}}{x_s}\Delta\theta_d,
\end{equation}
where $x_{\star s}$ is the distance from the Sun to the axion star. The net effect is that the echoes that reach the telescope will appear to have stimulating radiation that comes from an extended source disk, blurred by an amount $\Delta\theta_s$ relative to the idealized case. Notably, if this angle is much smaller than the angular size of the Sun, the compensation effect on the echo strength is nearly exact, yielding the same predicted echo strength as the idealized calculation.

The typical size of the angular blurring from the velocity dispersion within the axion stars is $\Delta\theta_d\approx2\sigma_{v\star}\lesssim10^{-9}$. So even with an $x_{\star s}=1000~$AU, the source disk is only extended by $\Delta\theta_s\lesssim10^{-6}~\text{rad}=0.2''$. This is smaller than the source disk at $\sim1''$ and much smaller than the size of the Sun and of any structures in its surface brightness. We therefore conclude that the internal velocity dispersion of the axion star will minimally impact the expected echo signal. Axion stars could also have rotation. However, the rotation velocity of the bound configuration is at most on the order of its virial velocity, which for a dilute axion star is on the same order as $\sigma_{v\star}$. Rotation therefore does not alter the conclusion above.

\section{Discovery prospects}
\label{sec:discovery}

Thus far, our discussion has focused on the echo produced by a single axion star at a known location. In practice, the positions and velocities of nearby axion stars are unknown, and we can only make probabilistic statements via the properties of their phase space distribution. The echo flux scales as $x_\star^{-2}$, so the sensitivity of a search for axion star echoes is dominated by the closest observable encounter. Such a scenario is inherently stochastic due to shot noise in the local axion star population. If we are lucky enough that a nearby axion star happens to lie within the echoing region of the Sun, then even a small coupling $\gagg$ can produce a detectable signal. Conversely, if the nearest axion star is far away, we may not be able to observe an echo even with large couplings. This spread makes axion star echoes better suited as a \emph{discovery} tool than as a means of setting constraints. The sensitivity at a given confidence level is largely controlled by the probability that the nearest observable axion star is close enough to produce a detectable flux.\footnote{This is a frequentist probability, referring to the frequency of potential observations over a large number of realizations of the local axion star distribution. Our actual solar neighborhood is one such realization.}

In the following, we develop a statistical framework to quantify the discovery potential of axion star echoes. We first characterize the observable phase space of axion stars, then introduce the cumulative distribution function (CDF) of the nearest observable axion star distance as a key quantity governing our sensitivity. We discuss the dependence on telescope pointing and adopt simple benchmark choices before outlining an idealized observation scenario. We then derive how the discovery sensitivity scales with telescope parameters and observing strategy, and use this to project the sensitivity of SKA and of the drift scan telescopes CHIME and CHORD.

\subsection{Observable phase space}
\label{sec:phase-space}

\begin{figure}[ht]
    \centering
    \includegraphics[width=\linewidth]{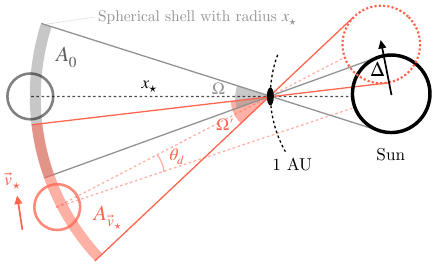}
    \caption{\textbf{Observable axion star phase space.} The gray region $A_0$ shows the region where an axion star at rest with respect to the Sun can have its echo reach the telescope, with solid angle $\Omega=\Omega_\odot$ on a spherical shell at distance $x_\star$ from the observer. For an axion star with velocity $\vec v_{\star}$, the region $A_{\vec v_\star}$ corresponds to an echo that can reach the telescope, as determined by the shifted image and the observer. In general, its solid angle $\Omega' \neq \Omega$.}
    \label{fig:phase-space}
\end{figure}

Consider first an axion star at rest with respect to the Sun. It produces an observable echo only if it lies within the cone subtended by the Sun as seen from the telescope, with solid angle $\Omega=\Omega_\odot$. The volume in a shell of width $dx_\star$ from which an echo can reach the telescope is $\Omega_\odot\, x_\star^2\, dx_\star$, shown as $A_0$ in Fig.~\ref{fig:phase-space}, where $x_\star$ is the distance from the observer to the axion star. For an axion star moving with velocity $\vec v_\star$, the image formed by the echo ray is shifted from the Sun by $\vec\Delta=2x_{\star s}\vec v_\star$, and the corresponding region is shown as $A_{\vec v_\star}$, which in general has a solid angle $\Omega'\neq \Omega_\odot$, because the distance to the image has shifted. The center of the region $A_{\vec v_\star}$ is shifted from that of $A_0$ such that, according to Eq.~\eqref{eq:sin-theta-i}, $\sin\theta_i=2v_{\star\perp}x_{\star s}/x_s\equiv\Delta_\perp/x_s$,
where $\Delta_\perp$ is the component of $\vec\Delta$ perpendicular to the echo axis. Since $\sin\theta_i\leq1$, this transverse shift is bounded, $\Delta_\perp\leq x_s$. When $|\vec\Delta|$ is large, the region $A_{\vec v_\star}$ must therefore lie nearly along the axis defined by $\vec\Delta$, so that $\Delta_\perp$ stays small.

In an observation scenario, the telescope has a given field of view $F$, and the observable region of axion stars $\Omega_\text{obs}$ on the spherical shell $d x_\star$ is $A_{\vec v_\star}\cap F$, which is a function of $x_\star$, $\vec v_\star$, and $F$. We can integrate over the axion stars' velocity distribution $f(v)$ to obtain the differential size of the observable phase space
\begin{equation} \label{eq:dNdx}
    \frac{dN}{d x_\star} = n_\star\,x_\star^2\int f(\vec{v}_\star)\,d^3 \vec{v}_\star\,\Omega_\text{obs}(x_\star, \vec{v}_\star, F).
\end{equation}
In practice, we approximate the telescope's instantaneous field of view as a disk (with the diameter as the FWHM of the primary beam), and numerically evaluate the intersection area with the cone formed by the shifted image. At small $x_\star$, the image shift $\vec \Delta$ is small, and $A_{\vec v_\star}$ can easily be contained within the telescope's field of view, so $\Omega_\text{obs}\approx\Omega_\odot$ and Eq.~\eqref{eq:dNdx} reduces to $dN/dx_\star=n_\star x_\star^2\Omega_\odot$. At large $x_\star$, the behavior is qualitatively different. At a fixed pointing, a transverse velocity $\vsp$ displaces the echo intercept region by $2\vsp x_{\star s}$, so at distance $x_{\star}$ only velocities within a window of radius $\sim R_\odot/2x_{\star s}$ around the pointing-dependent required velocity land the intercept on the Earth. The velocity-space area of this window shrinks as $x_\star^{-2}$, cancelling the $x_\star^2$ volume growth of the shell: for the Sun, $dN/dx_\star\sim x_\star^0$, i.e. $N(x_\star)$ grows only linearly with distance. We discuss the scaling of $N(x_\star)$ in more detail in Sec.~\ref{sec:scaling}.

\subsection{Nearest observable axion star}
\label{sec:nearest}

Since the echo flux is dominated by the closest encounter, the relevant statistical quantity is the distance to the nearest observable axion star. We define the expected number of observable axion stars within distance $x$ as
\begin{equation}
    N(x) \equiv \int_0^x \frac{dN}{dx_\star}\, dx_\star.
\end{equation}
Assuming axion stars are randomly distributed and follow Poisson statistics, the probability that at least one observable axion star lies within distance $x$ is
\begin{equation} \label{eq:xn-cdf}
    P(x_\text{nearest} < x) = 1 - e^{-N(x)}.
\end{equation}
$P$ can also be interpreted as the cumulative distribution function (CDF) of the random variable $x_\text{nearest}$. 

\begin{figure}[ht!]
    \centering
    \includegraphics[width=\linewidth]{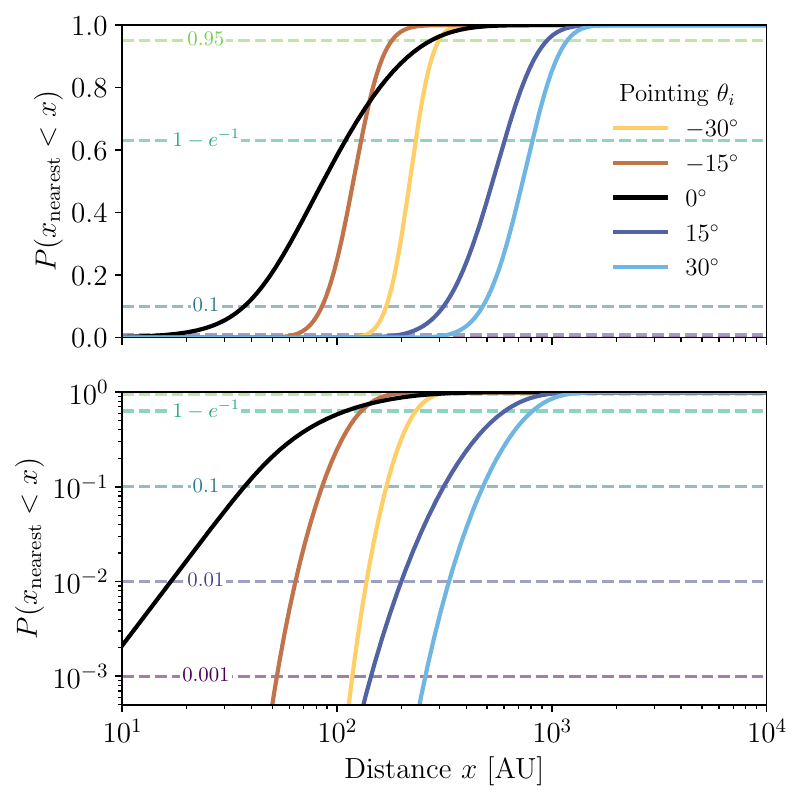}
    \caption{\textbf{Cumulative distribution of the distance to the nearest observable axion star} over 10 years of SKA observation, for pointings consistently offset from the solar antipodal direction by $0^\circ$, $\pm15^\circ$ and $\pm30^\circ$. A positive offset is defined as the bulk motion direction on the celestial sphere. On average, it is best to point at the solar antipode or slightly against the transverse bulk velocity to offset the image shift. For this example, we assume an axion star number density of $n_\star=2.5\times10^{-5}$/AU$^3$, corresponding to the ALP star scenario with $m_a=1~\mu$eV and $f_\star=0.4$. The SKA instantaneous FOV has a FWHM of $5.1^\circ$ at the frequency corresponding to this axion mass.}
    \label{fig:distance-cdf}
\end{figure}

The CDF is directly connected to our discovery sensitivity. For a given coupling $\gagg$ and instrumental noise level, there exists a maximum distance $x_\text{max}$ beyond which the echo flux falls below the detection threshold. The probability of detection is then $P(x_\text{nearest}<x_\text{max})$. To determine the sensitivity in $\gagg$ vs. $m_a$ space, we fix this probability to a target value $p$ and invert Eq.~\eqref{eq:xn-cdf} to find the required coupling: small $p$ corresponds to an optimistic, ``lucky'' discovery scenario, while $p = 0.95$ yields the 95\% projected limit.

The CDF also depends on the telescope pointing, which enters Eq.~\eqref{eq:dNdx} through the field of view $F$. On a shell at fixed $x_\star$, the most favorable pointing is offset from the antipode, against the bulk transverse velocity, by the angle $\theta_i$ of Eq.~\eqref{eq:sin-theta-i} evaluated at $v_\perp = v_{\text{bulk},\perp}$. This optimum, however, changes with distance, since nearby axion stars are best observed close to the antipodal direction, while more distant axion stars require a larger angular offset to compensate for a larger deflection.

\subsection{Observation}
\label{sec:pointing}

In practice, a search for axion star echoes benefits from observations over many nights, during which the telescope pointing will be dictated by scheduling constraints rather than being freely optimizable. Even on a fixed date, the solar antipodal direction moves across the sky over the course of the night. Given these complications, we do not attempt to model the pointing scheme of a real observation campaign, but instead evaluate the CDF at a small set of fixed offsets from the antipodal direction $\theta_i=0^\circ$, $\pm15^\circ$ and $\pm30^\circ$, along the transverse direction on the celestial sphere set by the axion star bulk velocity (i.e. the dark matter wind), with the positive direction corresponding to an offset in the same direction as the bulk velocity.

Note that in this simple configuration, the pointing is \emph{always} offset by the same value. We present these as reference configurations in place of a realistic observation run. Fig.~\ref{fig:distance-cdf} shows the $x_\text{nearest}$ CDF for these reference pointings for an example scenario of ALP stars with $m_a=1~\mu$eV and $f_\star=0.4$, accumulated over 10 years of observation. Pointing at the solar antipode maximizes the probability of a nearby, ``lucky'' encounter, while a modest offset against the transverse bulk velocity, which compensates the image shift, minimizes $x_\text{nearest}$ at high confidence. It is apparent that the CDF of $x_\text{nearest}$ and hence the expected sensitivity depend quite significantly on the pointing. Nevertheless, a realistic campaign should outperform the least favorable reference pointing in a direction far from the solar antipode. As shown below in the discussion around Eq.~\eqref{eq:radiometer}, the signal-to-noise ratio grows only as $t_\text{obs}^{1/2}$, whereas the observable phase space varies considerably more steeply with the pointing offset. A session that passes through a favorable range of offsets for only part of a night therefore retains much of the corresponding gain in phase space, paying only the square root of the reduced dwell time. For this reason, we do not consider very large deviations from the solar antipodal point. For the observation time, we adopt a fixed value of
\begin{equation}
    t_\text{obs}=R_\odot/v_\oplus \approx 6.5~\text{hours},
\end{equation}
halfway between zero and the maximum $2R_\odot/v_\oplus$ echo crossing time. Since $\text{S/N}\propto t^{1/2}$, the sensitivity to $\gagg$ scales only as $t_\text{obs}^{-1/4}$, making our results very weakly dependent on this choice.

As an observation campaign extends over many nights, each session would access an essentially independent region of the axion star phase space. The independence follows from the fact that the echo intercept region has a size $\approx R_\odot$, which the Earth traverses in at most $2R_\odot/v_\oplus \approx 13$~hours. Since successive nights are separated by $\sim 24$~hours, the echo region, produced by a specific combination of axion star location and relative velocity, is essentially non-overlapping and corresponds to a distinct region in phase space. Over longer timescales, the axion stars themselves move at $v_\star \sim 220\,\text{km/s}$, traversing $\sim 50\,\text{AU}$ per year, meaning that there is gradual turnover in the local population. The echo intercept region of a given axion star drifts by $\sim v_{\star\perp}(1\,\text{AU}/x_{\star s})\times1\,\text{yr}\approx100\,R_\odot\,(100\,\text{AU}/x_{\star s})$, which exceeds its own size for $x_{\star s}\lesssim10^4$~AU; in other words, an axion star moves far out of the narrow region of phase space it occupied a year earlier. The same calendar date in successive years therefore probes an independent region of axion star phase space. 

\subsection{Scaling of discovery sensitivity}
\label{sec:scaling}

In the following, we sketch out how the axion star echo discovery sensitivity depends on the observing strategy and telescope parameters, and use the resulting scaling to inform different strategies.

At fixed axion star mass and source brightness, the echo flux scales as $S_e\propto x_\star^{-2}$. Focusing on small discovery probability, the probability of Eq.~\eqref{eq:xn-cdf} becomes $p=P(x_\text{nearest}<x_\star)\approx N(x_\star)$, the expected number of observable axion stars within distance $x_\star$. As discussed in Sec.~\ref{sec:phase-space}, when $x_\star$ is small, the telescope FOV contains all of $A_{\vec v_\star}$, independent of $\vec v_\star$, so
\begin{equation} \label{eq:N-scaling}
    N(x_\star)\propto n_\star\,\Omega_\odot\,x_\star^3~f(x_\star),
\end{equation}
with efficiency $f(x_\star)\approx1$. As $x_\star$ grows larger, the echo image is displaced further from the antipodal direction, by $\theta_i\approx2\vsp x_\star/x_s$. The images of a population with spread in velocity $\sigma_v$ then spread over an angular radius $\sim2\sigma_v x_\star/x_s$ that grows with $x_\star$. The efficiency starts to drop from unity after the spread saturates the FOV, i.e., when $x_\star$ reaches the \emph{focused range},
\begin{equation} \label{eq:xf}
    x_f\equiv \frac{\Delta\theta_\text{FOV}\,x_s}{2\sigma_v}\approx57~\text{AU}\left(\frac{\Delta\theta_\text{FOV}}{2.5^\circ}\right).
\end{equation}
Beyond this range, the beam only accepts a disk of radius $\Delta\theta_\text{FOV}x_s/2x_\star$ in the transverse velocity plane (assuming $x_\star\gg x_s$), which shrinks as $x_\star^{-2}$, so that $f(x_\star)\propto\Omega_\text{FOV}\left(x_s/2\sigma_v x_\star\right)^2$ when $f(\vec v_\star)$ is near constant in the accepted region. The number of axion stars expected is then separated into two regimes
\begin{equation}\label{eq:N-regimes}
    N(x_\star)\propto\begin{cases}
        n_\star\,\Omega_\odot\,x_\star^3 & x_\star\ll x_f,\\[6pt]
        n_\star\,\Omega_\odot\,\Omega_\text{FOV}\,\dfrac{x_s^2}{\sigma_v^2}\,x_\star & x_\star\gg x_f.
    \end{cases}
\end{equation}
At large $x_\star$, $N(x_\star)$ grows only linearly with distance.

For the echo flux signal, at a fixed probability $p$ or a fixed $N(p)$ through Eq.~\eqref{eq:xn-cdf}, $S_e\propto x_\star^{-2}\propto N^{-2/3}\text{ or }N^{-2}\Omega_\text{FOV}^2$. The instrument noise is given by
\begin{equation}
    \sigma_N=\frac{2k_B/S_\mathrm{tel}}{\sqrt{N_\mathrm{pol}\,\Delta\nu\,t_\mathrm{obs}}},
\end{equation}
where $S_\mathrm{tel}=A_\mathrm{eff}/T_\mathrm{sys}$ is the telescope sensitivity, $N_\text{pol}$ is the number of polarizations, $\Delta\nu$ the bandwidth, and $t_\text{obs}$ the integration time per pointing. The signal is given by $S_e/\Delta\nu$, so at a fixed discovery probability $p$, the signal-to-noise ratio is given by the radiometer equation,
\begin{equation}\label{eq:radiometer}
    \text{S/N}=\frac{ S_e\,S_\text{tel}}{2k_B}\sqrt{N_\text{pol}\,t_\text{obs}/\Delta\nu}.
\end{equation}
Extracting the telescope-dependent factors, a figure of merit (FoM) for discovery can be written as
\begin{equation}\label{eq:fom}
    \text{FoM}=S_\text{tel}\sqrt{N_\text{pol}\,t_\text{obs}/\Delta\nu}\times
    \begin{cases}
        1 & x_\star(p)\ll x_f,\\[6pt]
        \Omega_\text{FOV}^2 & x_\star(p)\gg x_f,
    \end{cases}
\end{equation}
where $x_\star(p)$ is the characteristic distance associated with probability $p$. Notably, the telescope FOV enters only when $x_\star$ is outside the focused range. Within the range, the entirety of the velocity space is accessible, and no benefit is gained by including more observation directions. Beyond the focused range, the FOV enters quadratically, favoring wide-field scanning over deep pointings. As noted before, however, this scaling only holds for a small FOV for which $f(\vec v_\star)$ is nearly constant over the velocity space admitted by the FOV.

For a fixed total observing time $T$, one can consider splitting the time among $N_\text{pointing}$ pointings, compared to a single pointing. The observation time will decrease as $t_\text{obs}\rightarrow t_\text{obs}/N_\text{pointing}$, however, the FOV is boosted linearly $\Omega_\text{FOV}\rightarrow N_\text{pointing}\Omega_\text{FOV}$. The effect on the signal-to-noise is $N_\text{pointing}^{-1/2}$ (deep integration slightly favored) or $N_\text{pointing}^{3/2}$ (scanning favored), depending on the regime of the characteristic $x_\star$.

For a fixed array, one can consider splitting the array into $N_\text{arr}$ independent sub-arrays. In terms of noise, the number of baselines drops as $N_\text{arr}^2$, raising the noise by $N_\text{arr}$. However, the independent sub-arrays can in principle boost the FOV by a factor of $N_\text{arr}$. The effect on signal-to-noise will be $N_\text{arr}^{-1}$ or $N_\text{arr}^1$, depending on the $x_\star$ regime.

\begin{figure}[ht]
    \centering
    \includegraphics[width=\linewidth]{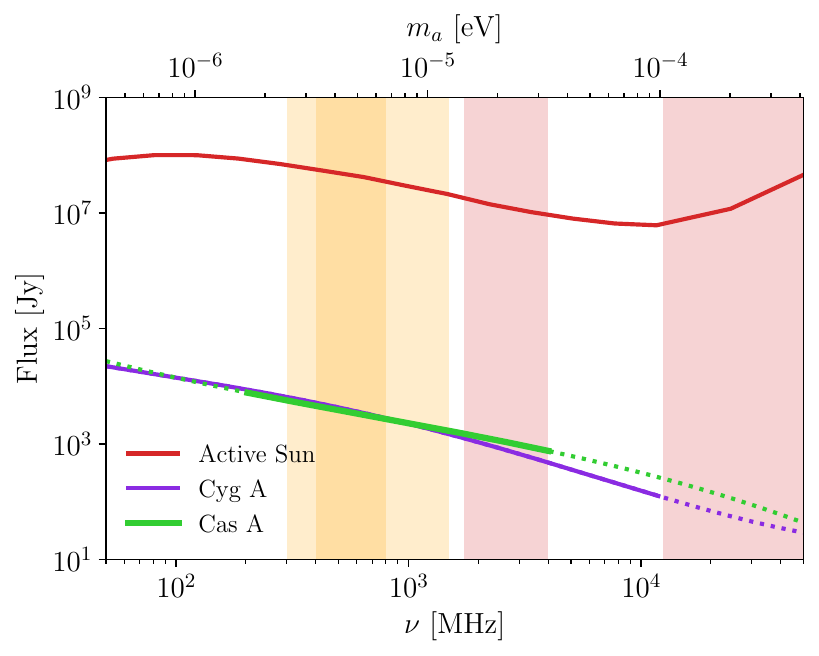}
    \caption{\textbf{Flux of an active Sun and distant sources in observing frequency ranges.} The disk-integrated flux of an active Sun exceeds that of the two brightest compact radio sources, Cas~A and Cyg~A, by $\sim4$ orders of magnitude across the SKA band. The spectra of Cas~A and Cyg~A follow Eq.~\eqref{eq:pb-flux} with the coefficients of Table~\ref{tab:flux-coeffs}. The solid portions are calibrated, and the dotted portions are extrapolated. The active-Sun spectrum is from Ref.~\cite{ho2008solar}. The narrow green band indicates CHIME's frequency range, and the wide green band indicates CHORD's. SKA-II's frequency range spans the whole figure, while for SKA-I, the red bands indicate frequency ranges not yet planned for deployment.}
    \label{fig:flux}
\end{figure}

We further stress that the expected $x_\star$ regime can be in the focused range for small, discovery $p$, while outside for large, limit-setting $p$, so that different instruments may be favored for the two purposes, as we will further see in Secs.~\ref{sec:sens-ska}--\ref{sec:drift-scan}. We also stress that the above calculations are specific to a nearby source (i.e. the Sun). For a distant source, $x_{\star s}/x_s\to1$ and the deflection is no longer amplified, and $\theta_i\approx\theta_d\approx2\vsp$ regardless of $x_\star$, so the image spread does not grow (and can fit into the FOV in most cases). The phase space keeps growing as $x_\star^3$, whereas the solar case would flatten to $x_\star$. This is the reason why distant sources can overtake the Sun at large $x_\star$ despite having weaker flux, as discussed in Sec.~\ref{sec:distant-sources}.

\subsection{Sensitivity estimate for SKA}
\label{sec:sens-ska}

For the stimulating radiation flux, we adopt fiducially the disk-integrated spectrum of an active Sun from Fig. 1 of Ref.~\cite{ho2008solar}, shown in Fig.~\ref{fig:flux}. For simplicity, we take the entire disk to have the average intensity. As the echo flux is linear in the flux of the stimulating radiation, the sensitivity scales as $\gagg\propto S_{\odot,\nu}^{-1/2}$. A detection is therefore not set by the time-averaged solar flux, but driven by the strong episodes of activity. We adopt the active Sun as the fiducial flux and further discuss the solar variability in Sec.~\ref{sec:discussion}.

\begin{figure*}[ht]
    \centering
    \includegraphics[width=\textwidth]{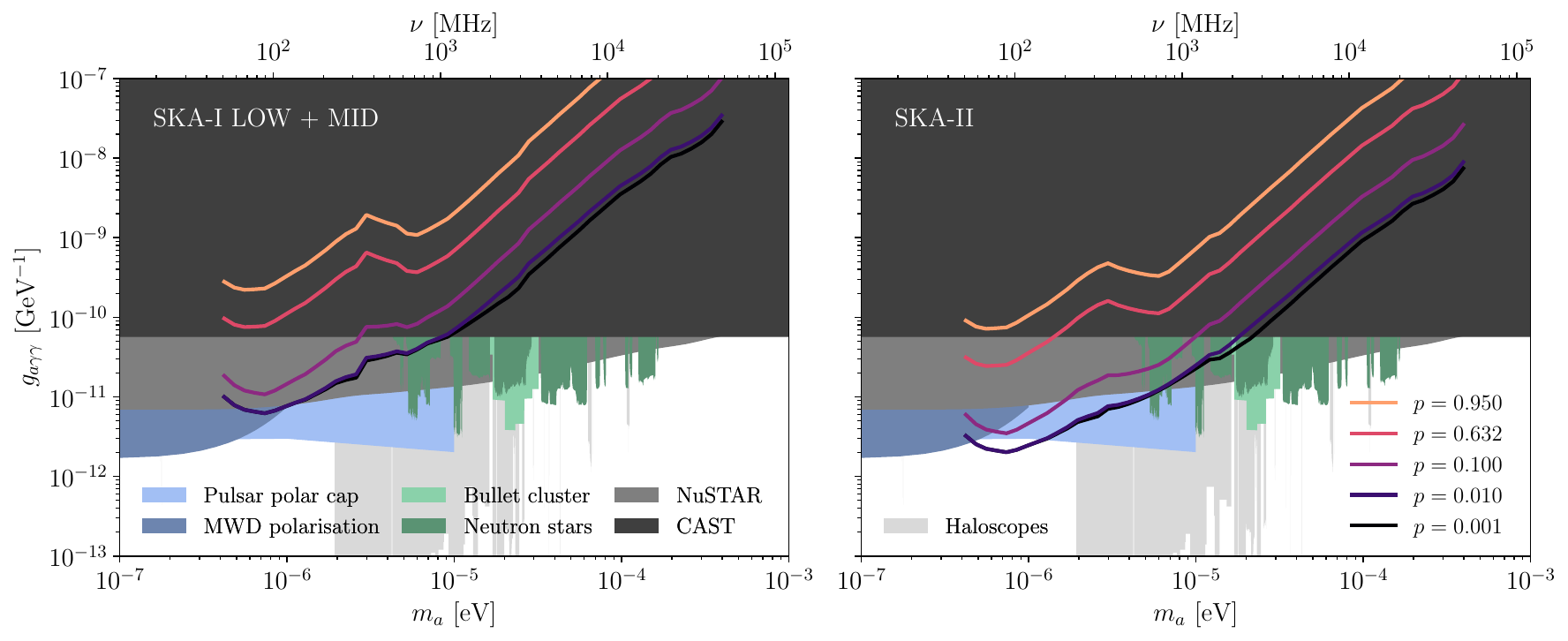}
    \caption{\textbf{SKA sensitivity projection for ALPs.}
    Each curve corresponds to a frequentist probability $p$ that at least one observable axion star lies close enough to produce a detectable echo in 10-year SKA data: small $p$ represents an optimistic, ``lucky'' discovery scenario, while $p = 0.95$ yields the 95\% exclusion limit. In this figure, the telescope is assumed to always point to the solar antipode. In App.~\ref{app:sens-pointing}, we show the cases where the telescope consistently points $\pm15^\circ$ and $\pm30^\circ$ away from the antipode, along the direction of the axion star bulk velocity. The realistic expected sensitivity is between these cases and dependent on the actual pointing trajectory.}
    \label{fig:sens-ska-alp}
\end{figure*}

\begin{figure*}[ht]
    \centering
    \includegraphics[width=\textwidth]{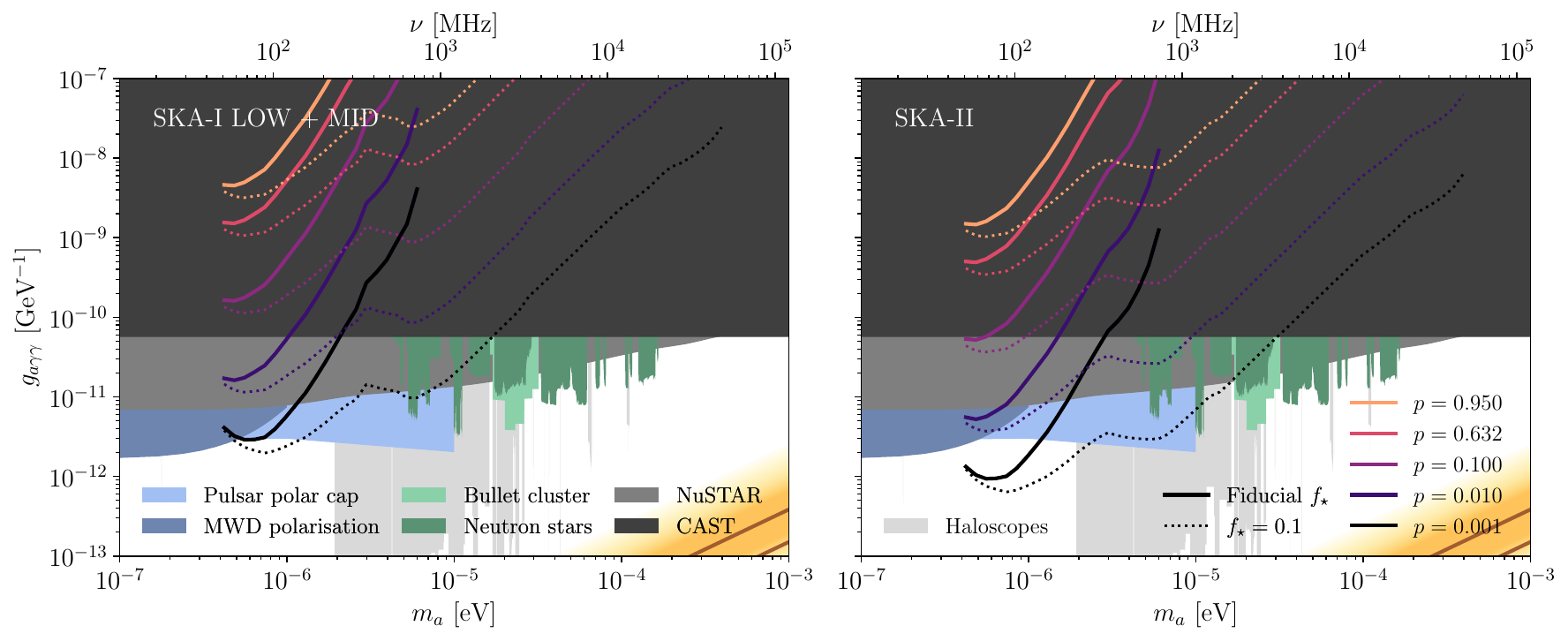}
    \caption{\textbf{SKA sensitivity projection for the QCD axion.} Same as Fig.~\ref{fig:sens-ska-alp}, but for the QCD axion. The solid lines assume the $f_\star$ shown in Fig.~\ref{fig:fstar}, while the dotted line uses $f_\star=0.1$, motivated by the abundance from axion string production (see text). We similarly show off-antipode pointings in App.~\ref{app:sens-pointing}. The upper and lower yellow lines correspond to the KSVZ and DFSZ axions, respectively.}
    \label{fig:sens-ska-qcd}
\end{figure*}

We now estimate the sensitivity of the Square Kilometre Array (SKA) to axion star echoes. SKA is among the most sensitive radio telescopes under construction, and its broad frequency coverage makes it well suited for this search. SKA-Low operates in the 50--350~MHz band, SKA-Mid covers 0.35--15.3~GHz, and the planned second phase (SKA-II) extends this sensitivity further~\cite{Braun:2019gdo}. These frequency ranges correspond to axion masses spanning roughly $m_a \sim 10^{-6}$~eV to $\sim 10^{-4}$~eV, covering a broad region of axion parameter space.

We first note that the echo image size is similar to SKA's arcsecond-scale resolution. The angular size of the echo image is set by the ratio of the axion star radius to its distance,
\begin{equation}
    \theta_\star \sim \frac{2R_\star}{300~\text{AU}} \approx 6'',
\end{equation}
where we have used the fact that $R_\star \sim R_\odot$ for our fiducial QCD axion star parameters, and that the nearest observable axion star is typically $\gtrsim 300$~AU away. For SKA-Low, most of the baselines are shorter than $\sim 40$~km~\cite{Braun:2019gdo}; at its highest frequency of 350~MHz, this corresponds to a synthesized beam of $\theta_\text{beam} \approx 4''$. For SKA-Mid, the inner core and the majority of baselines are shorter than $\sim 10$~km~\cite{Braun:2019gdo}, and at peak sensitivity $\sim$~GHz, the beam size is $\theta_\text{beam} \sim 5''$. While the longest baselines can in principle resolve the echo image, some sensitivity is still retained, since for an image extending over $N_\text{pix}$ resolution elements, the penalty on S/N is $\sim\sqrt{N_\text{pix}}\approx l_b/l_\text{resolve}$, the ratio between the baseline and the minimal resolving baseline. We will take into account this reduction effect in all further analyses.

Assuming the echo image is unresolved in most baselines, we can estimate the signal-to-noise ratio using the radiometer equation \eqref{eq:radiometer}. We take $N_\mathrm{pol} = 2$ and $t_\text{obs} = R_\odot/v_\oplus \approx 6.5$~hours, corresponding to the typical crossing time of the echo (within one night's observation). Though Doppler-shifted, the intrinsic echo linewidth is set by the internal velocity dispersion of the axion star, $\sigma_{v\star} \sim 10^{-9}$, and is beyond the reach of realistic frequency resolution. We therefore present sensitivity for $\Delta\nu/\nu = 10^{-6}$, an optimistic but achievable value \cite{Braun:2019gdo}. Over the $\sim6.5$~h observation window, the Earth's rotation ($\sim10^{-6}$ speed of light) and, to a lesser extent, orbital motion can produce a Doppler shift to the echo signal by $\sim 10^{-6}$. However, this drift can be corrected by transforming the data to the heliocentric frame, in which case the echo frequency is constant.

For $S_\mathrm{tel}$ of SKA-Low, SKA-Mid, and SKA-II, we read values from Fig.~8 of Ref.~\cite{Braun:2019gdo} as a function of frequency, with SKA-Low achieving $S_\mathrm{tel} \sim 1000~\text{m}^2/\text{K}$ at 110~MHz, SKA-Mid peaking at $S_\mathrm{tel} \sim 1200~\text{m}^2/\text{K}$ around 1~GHz, and SKA-II projected to reach $S_\mathrm{tel} \sim 10^4~\text{m}^2/\text{K}$ over a broad frequency range. Note that $T_\mathrm{sys}$ in Ref.~\cite{Braun:2019gdo} already includes contributions from receiver noise, spillover, and sky temperature, and the sensitivity includes all relevant efficiencies. 

For a fixed axion mass $m_a$ and coupling $\gagg$, the echo flux $S_e$ depends on the distance to the nearest observable axion star [Eq.~\eqref{eq:Se-integrated}], which is a stochastic variable. Its probability distribution follows from the CDF derived in Eq.~\eqref{eq:xn-cdf}: at a given $p$ value, the CDF determines the characteristic nearest-neighbor distance $x_\star(p)$, and thus the echo flux $S_e(p)$, which in turn gives $\text{S/N}(p)$ via Eq.~\eqref{eq:radiometer}. Setting $\text{S/N} = 1$ as a sensitivity benchmark, we solve for the minimum coupling $\gagg$ required for detection at each $m_a$ and $p$. We show the resulting sensitivity projections for ALPs in Fig.~\ref{fig:sens-ska-alp}, and for QCD axions in Fig.~\ref{fig:sens-ska-qcd}. The sensitivity is best around $m_a\sim1~\mu$eV, where SKA-II can reach $\gagg\sim 10^{-12}~\text{GeV}^{-1}$ for ALPs and QCD axions at $p=0.001$. The orders of magnitude between the $p=0.001$ and $p=0.95$ curves reflect the Poisson noise in the distance to the nearest observable axion star. For the QCD axion, the curves with fiducial $f_\star$ end at $m_a\approx6~\mu$eV, the upper end of the mass range for which a non-trivial $f_\star$ is expected. We presently do not consider widening the area reached by SKA each night, i.e. by mosaicking around the solar antipode with multiple pointings, as the actual survey strategy is uncertain. We will return to this possibility in Sec.~\ref{sec:discussion}.

\begin{figure*}[ht]
    \centering
    \includegraphics[width=\textwidth]{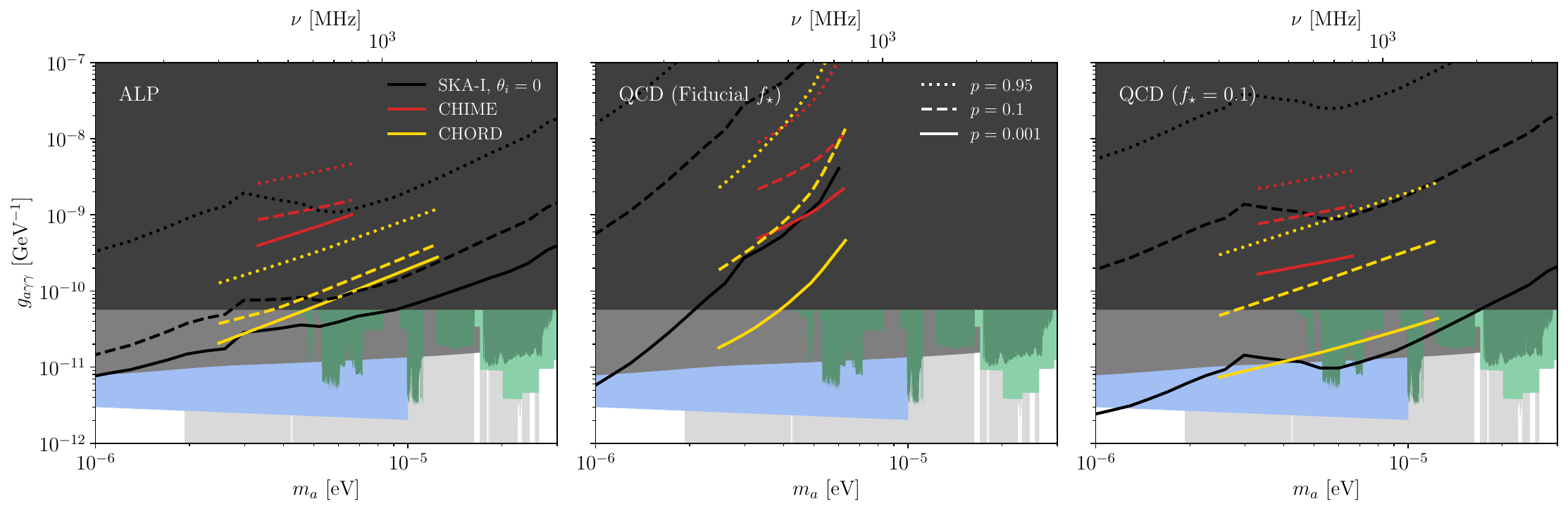}
    \caption{\textbf{Drift scan sensitivity compared to SKA.} CHIME and CHORD for ALPs and QCD axions with the fiducial $f_\star$ and  $f_\star=0.1$, compared to SKA-I pointed at the solar antipode, at $p=0.001$, $0.1$, and $0.95$. The shaded existing limits are the same as in Fig.~\ref{fig:sens-ska-alp}. Notably, CHORD performs better in the cases of low $f_\star$ (as for fiducial QCD axion stars), since the sensitivity benefits the most from a large scan area (see Sec.~\ref{sec:scaling}).}
    \label{fig:sens-driftscan}
\end{figure*}

\subsection{Drift scan search with CHIME and CHORD}
\label{sec:drift-scan}

The figure of merit of Eq.~\eqref{eq:fom} suggests that, when the nearest observable axion star is expected to lie outside of the focused range, a larger FOV improves the discovery sensitivity. Within the focused range, $\Omega_\text{obs}$ is limited by $\Omega_\odot$. Only outside the focused range does a larger FOV add observable phase space. This motivates a serious consideration of wide-field drift scan telescopes such as CHIME~\cite{CHIME:2022dwe} and CHORD~\cite{Vanderlinde:2019tjt}, which survey a large strip of sky each night as the Earth rotates. We emphasize that the $\Omega_\text{FOV}^2$ scaling of Eq.~\eqref{eq:fom} holds only for a small FOV, over which $f(\vec v_\star)$ is roughly constant across the admitted velocity space. For the large scan areas considered here the gain is weaker, so we evaluate Eq.~\eqref{eq:dNdx} directly rather than relying on the figure of merit.

A drift scan telescope can be viewed as having many individual pointings within a single night, each with the instantaneous FOV and an integration time of $t_\text{obs}=t_\text{transit}$, the time for a point on the sky to cross the FOV. These pointings can be combined into a single effective FOV equal to the entire scan area $S$, since 1) $t_\text{transit}\ll t_\text{echo}\sim6.5$~h, so the echo of a given axion star is either on or off during its transit through the FOV; 2) the solar antipode moves by only $\sim0.5^\circ$ per night, much less than the FOV, so the region $A_{\vec v_\star}$ stays mostly fixed over the night. This simplifies the calculation and allows us to reuse the framework for pointing telescopes described in Sec.~\ref{sec:sens-ska}. One caveat is that $t_\text{transit}\propto1/\cos\delta$ varies with declination $\delta$ across $S$. We conservatively adopt the minimum over $S$ to simplify the calculation, which costs little in terms of projected sensitivity, as $\text{S/N}\propto t_\text{obs}^{1/2}$. 

The above reasoning allows us to still use Eq.~\eqref{eq:dNdx}, with the FOV $F$ replaced by the scan area $S$. We take $S$ to be a rectangle extending over the entire 12~hours of the night sky, between fixed declinations each night. (In practice, for simpler phase space integration, we approximate $S$ as a rectangle in the rectilinear angular coordinate $(a,b)$ about the solar antipode, with $a$ spanning East-West, and $b$ North-South. Constant $b$ lines are great circles, and the rectangle is shorter when $a\rightarrow\pm90^\circ$ near the horizon, making the approximation slightly conservative.) As the axion star dark matter wind and the solar antipode declination vary each night, we sum over each night of the year and consider the accumulated observations over 10 years, as with SKA.

In the following, we consider two drift scan instruments, CHIME~\cite{CHIME:2022dwe} and CHORD~\cite{Vanderlinde:2019tjt}. CHIME consists of four $20\times100$~m cylinders that operate from 400--800~MHz, with 20$\times$78~m illuminated in each cylinder. Its instantaneous FOV spans $\sim120^\circ$ North-South and 2.5--1.3$^\circ$ East-West from 400--800~MHz (conservative, as the measured beam is slightly wider~\cite{CHIME:2022dwe}), corresponding to a transit time of $\approx10$--$5$~min on the celestial equator. We take the scan area $S$ to be a fixed band with zenith angle within $\pm60^\circ$ from the instrument latitude 49.3$^\circ$. We adopt an aperture efficiency of $\eta_A=0.5$ and a system temperature of $T_\text{sys}=50~$K, which yields a sensitivity of $S_\text{tel}=\eta_AA_\text{illu}/T_\text{sys}=62.4$~m$^2$/K. Similar to pointing telescopes, we apply a penalty of $\sqrt{N_\text{pix}}$ when the source is resolved. We take the baseline corresponding to the synthesized pixel size to be $l_b=100$~m. In the frequency domain, we assume a resolution of $\Delta\nu=390$~kHz, the resolution of CHIME's native polyphase filter bank. While data products exist beyond this resolution, they are for shorter integrated or saved time~\cite{CHIME:2022dwe}. Similar to SKA, we use $\text{S/N}=1$ to denote the sensitivity threshold. 

We also consider CHORD, which consists of 512 6-m dishes operating at 300--1500~MHz in drift scan, with adjustable elevation \cite{Vanderlinde:2019tjt}. For an optimistic estimate and comparability to SKA, we assume fiducially that the dishes are pointed at the solar antipode declination each night, and the scan area $S$ is a band centered on it with a width equal to the primary beam size $1.2\lambda/D$. We take the aperture efficiency to be 0.5, with system temperature $T_\text{sys}=30$~K, resulting in a sensitivity of $S_\text{tel}\approx240~\text{m}^2/\text{K}$. The transit time $t_\text{transit}\approx46$--$9$~min from 300--1500~MHz. We take the baseline for the synthesized beam to be approximately the side length of the array, at $l_b=150$~m. Optimistically, we take the frequency resolution to be $\Delta\nu/\nu=10^{-6}$, to be comparable with our SKA estimate. We similarly adopt the sensitivity benchmark $\text{S/N}=1$. For comparison, we also include a sensitivity estimate for the scenario where the telescope is always pointed at the zenith, in which case the solar antipode is never directly in the scan area (modulo the image shift due to axion star bulk velocity). We expect this case to be generally weaker. Realistically, the elevation will take on many values throughout the campaign. We show the sensitivity of the zenith case in App.~\ref{app:chord-zenith} in Fig.~\ref{fig:sens-chord-zenith}.

We show the drift scan telescopes' sensitivity in Fig.~\ref{fig:sens-driftscan}, with a comparison to the SKA case with consistent antisolar pointing. The comparison follows the expectation of Sec.~\ref{sec:scaling}, where the large scan area is most beneficial (relatively) in the case of a low $f_\star$, corresponding to the case where the nearest axion star is expected outside of the focused range. For the QCD axion with the fiducial $f_\star$, in CHORD's frequency range, the axion star fraction can be as low as $f_\star\sim10^{-5}$, so that the nearest observable star lies beyond the focused range even at $p=0.001$. The drift scan sensitivity also varies much less with $p$ due to the larger sampled phase space and reduced Poisson noise. We conclude that drift scan telescopes excel at low axion star density and in setting a constraint due to the larger sampled phase space volume.

\section{Echoes of distant sources}
\label{sec:distant-sources}

In addition to the Sun, bright compact radio sources such as the radio galaxy Cyg~A and the supernova remnant Cas~A can serve as sources of stimulating radiation for axion star echo. In this Section, we detail the treatment of such distant sources, which is different from, although simpler than, that of the Sun.

We find that the prospects of discovering axion stars with distant sources are generally weaker than with the active Sun, mainly due to their relatively low flux at the frequencies of interest, lower for both sources by around 4 orders of magnitude, as shown in Fig.~\ref{fig:flux}. The observation constraint is also more demanding, requiring the telescope FOV to include the antipode of the sources to receive any echo flux, as opposed to the Sun, from which we expect some echoes even at a large angle to the antipode. Nevertheless, we find that the observable axion star phase space volume is more favorable than that of the Sun, so in the following, we will explore the distant point source case with a simplified and over-optimistic treatment for a comparison with the Sun, and show that the Sun is still an overall better target for axion star echo.

\begin{figure}[ht]
    \centering
    \includegraphics[width=\linewidth]{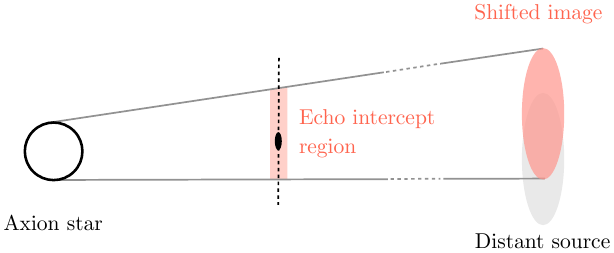}
    \caption{\textbf{Echo geometry of a distant source} is slightly different from the solar case. The radius of the echo intercept region $R_e$ is larger, resulting in a longer echo crossing time $t_\text{echo}$ despite the increased crossing speed, now dominated by $\vsp$. An axion star may be visible for many nights. However, the number of independent observations over a full campaign is also reduced.}
    \label{fig:distant-source}
\end{figure}

\subsection{Echo configuration}

The echo geometry simplifies when the source of the stimulating radiation is far away, $x_s\gg x_\star$, as is the case for the brightest compact radio sources beyond the solar system. Here, we will take the two brightest sources on the night sky, Cas~A, a supernova remnant at $x_s\approx3.4$~kpc, and Cyg~A, a radio galaxy at $x_s\approx232$~Mpc. In this limit $x_{\star s}/x_s\to1$, and Eq.~\eqref{eq:sin-theta-i} reduces to $\theta_i\approx\theta_d\approx 2\vsp$, meaning that the echo of a distant source will always arrive from within a few arcminutes of the antipode of the source, since $v_\star\lesssim0.001$. The echo flux is still given by Eq.~\eqref{eq:Se-integrated} with $\overline{I_{s,\nu}}$ now the surface brightness of the small patch of the source whose (shifted) image is in the echo cone. As in the solar case, the sampled patch of the source has the angular size of the axion star itself, $\sim 2R_\star/x_\star\sim$~arcseconds for fiducial parameters at $x_\star=300$~AU. Blurring is also negligible in this limit: the internal dispersion deflects echo rays by $\Delta\theta_d\approx2\sigma_{v\star}\sim10^{-9}$ and with $x_{\star s}/x_s\to1$ the compensating source patch is displaced by $\Delta\theta_s\approx\Delta\theta_d$, negligible compared to any sources viewed at best at the arcsecond resolution. The echo flux strength is unaffected.

The duration of the echo transient, however, can differ substantially from the solar case. For the Sun, the size and motion of the echo intercept region [Eq.~\eqref{eq:Re}] are both set by the Sun itself, with $R_e\approx R_\odot$ and $v\approx0$ in the solar frame. For distant sources, Eq.~\eqref{eq:Re} can be recast as
\begin{equation} \label{eq:Re-distant}
    R_e=R_\star + x_\star \theta_s / 2
\end{equation}
where $\theta_s$ is the angular extent of the source. For Cas~A with $\theta_s\approx5'$, at $x_\star=300$~AU the echo intercept region can have $R_e\approx45\,R_\odot$, much larger than the solar case. However, the echo intercept region (and the entire tube) sweeps past the Earth at the axion star's transverse velocity at $\vsp\lesssim 220$~km/s, which dominates over $v_\oplus$. In this case, a single encounter thus lasts
\begin{equation}\label{eq:tcross-distant}
    t_\text{echo}\sim\frac{2R_e}{\vsp}\gtrsim~3\text{ days}\;\left(\frac{x_\star}{300~\text{AU}}\right),
\end{equation}
extending to weeks for more distant or slower-moving stars, and can be much longer than the solar echo crossing time. During $t_\text{echo}$, the patch of the source sampled by the axion star drifts across the source, forming a one-dimensional slice of the source's brightness. For Cas~A, whose emission is concentrated in small bright spots, the echo would exhibit a characteristic temporal modulation that can be used to confirm the signal if observed.

\begin{figure}[ht]
    \centering
    \includegraphics[width=\linewidth]{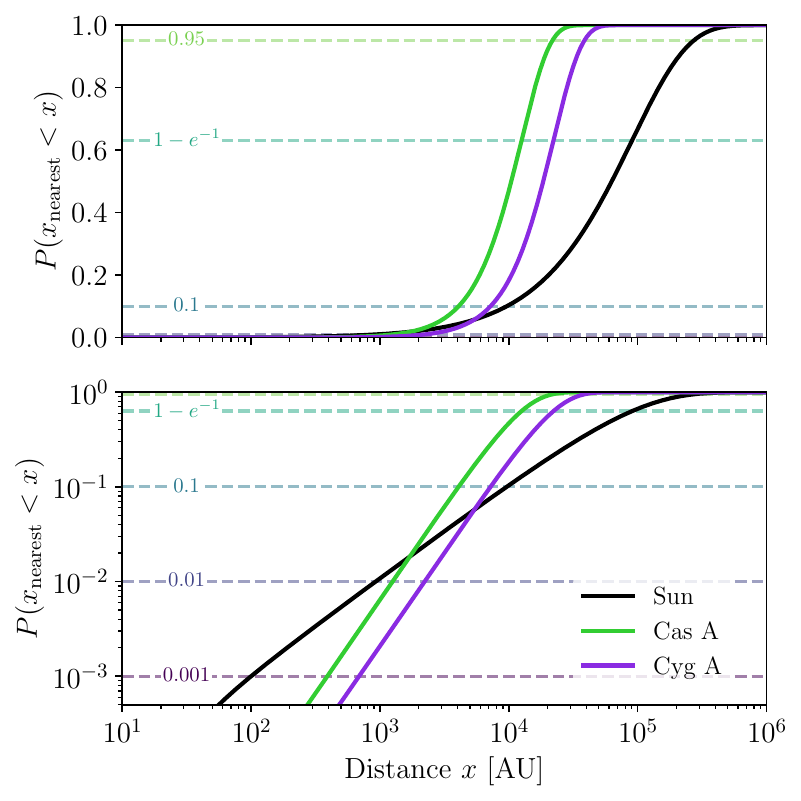}
    \caption{\textbf{Cumulative distribution of the distance to the nearest observable axion star for distant sources} compared to the Sun, over 10 years of SKA observation. The Sun is observed at the antipodal pointing $\theta_i=0$ of Fig.~\ref{fig:distance-cdf}, while the distant sources are optimistically assumed to have their antipode in the telescope FOV whenever it is in the night half of the sky. Note that the Sun wins at small distances, but the distant sources win at large distances, consistent with the sensitivity scaling discussed in Sec.~\ref{sec:scaling}. For this example, we assume an axion star number density of $n_\star=1.88\times10^{-7}$/AU$^3$, corresponding to the QCD axion star scenario with $m_a=1~\mu$eV at $f_\star=0.034$. The SKA instantaneous FOV has a FWHM of $5.1^\circ$ at this frequency.}
    \label{fig:cdf-distant}
\end{figure}

\subsection{Observable phase space}

The different hierarchy of motion speeds compared to the solar case also changes how the phase space is sampled. As a single crossing can last days to weeks, over multiple nights, we may sample the same axion star configuration rather than independent regions of phase space as in the solar case. The number of independent observations over a campaign is therefore set by $t_\text{echo}$, i.e. $N_\text{obs}\sim T/t_\text{echo}$ rather than by the number of nights, as we will quantify later.

\begin{figure*}[ht]
    \centering
    \includegraphics[width=\textwidth]{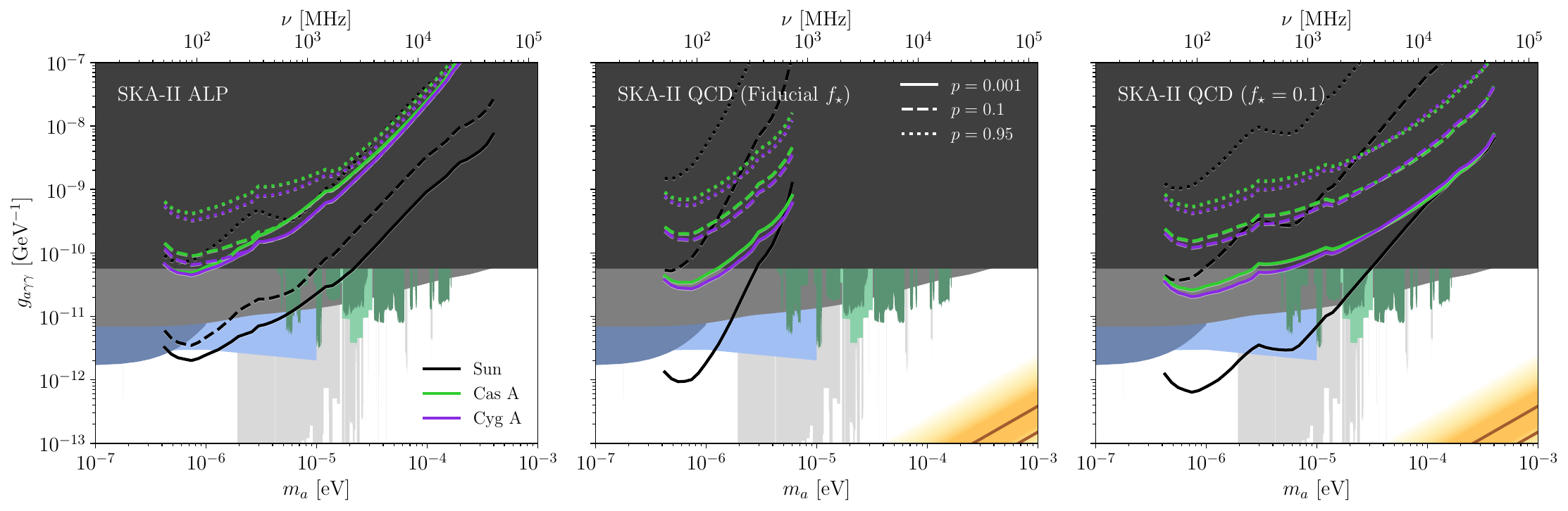}
    \caption{\textbf{Sensitivity of Cas~A and Cyg~A compared to the Sun}, for SKA-II, for ALP stars (left), QCD axion stars with the fiducial $f_\star$ (middle), and QCD axion stars with $f_\star=0.1$ (right), with optimistic assumptions for distant sources. Line styles denote the discovery probability $p$, and the Sun is observed at the antipodal pointing $\theta_i=0$.
    The Sun is in general the better target for small $p$. At large $p$, the distant sources may be better, due to the advantageous phase space scaling as discussed in Sec.~\ref{sec:scaling}.}
    \label{fig:sens-distant}
\end{figure*}

Over a period of $t_\text{echo}$, the $R_e$ circle sweeps out a stadium-shaped region at $\vsp$. To be consistent with the solar case, we conservatively count only the instantaneous echo intercept region per independent observation, ignoring the area $2R_e\vsp t_\text{echo}$ swept over one observation. (Since $t_\text{echo}\lesssim 2R_e/v_{\star\perp}$, and we count the $\pi R_e^2$ circle area, this approximation at most undercounts by a factor of $1+4/\pi$.) The differential number of axion stars visible in $d x_\star$ is
\begin{equation} \label{eq:dNdx-distant}
    \frac{dN}{dx_\star}=n_\star\pi R_e^2,
\end{equation}
where it is assumed that the telescope FOV covers the source antipode. In the case of the Sun, at large $x_\star\gg x_s$, the image displacement is amplified via $\sin\theta_i=2\vsp x_{\star s}/x_s$. Different pointings therefore select different regions in the velocity space, and the observable phase space decreases gradually as the pointing moves off the antisolar direction. For a distant source, $x_{\star s}/x_s\to1$, and $\theta_i$ is not amplified, and stays at the same order as $v_\star$. This means that $\Omega_\text{obs}$ is $\Omega_s$ with the FOV including the source antipode, and zero otherwise. This means that a distant source places a much more stringent constraint on the telescope's pointing. Nevertheless, to make a comparison to the solar case, we in the following calculate the sensitivity estimate if the source antipode is \emph{always} in the FOV, for the duration of the campaign.

\subsection{Sensitivity estimate}

As we expect the distant source case to be subdominant, we will not repeat the full phase space integral of Sec.~\ref{sec:phase-space}, but instead perform a simplified estimate using characteristic values of quantities, optimistic where possible. First, we take the maximum echo crossing time $t_\text{echo}=2R_e/\vsp$. Second, we assume the axion star has the dark matter bulk velocity of $220~$km/s. Since the direction to the distant source is fixed relative to the bulk velocity direction, we can compute $\vsp$ directly given the source, which turns out to be 82~km/s for Cas~A and 57~km/s for Cyg~A. Third, we assume that the source antipode can only be observed while it is in the night half of the sky. As the antisolar direction sweeps across the ecliptic plane over a year, this occurs exactly half of the year, and we take an observability efficiency of $\epsilon_\text{yr}=1/2$. Over a campaign of $T=10$~years of SKA observation, assuming over-optimistically that SKA is always on source whenever the antipode is observable, the number of independent observations is
\begin{equation} \label{eq:Nobs-distant}
    N_\text{obs}=\epsilon_\text{yr}~\frac{T}{t_\text{echo}}.
\end{equation}
It is also worth noting that for $x_\star\gtrsim6\times10^3$~AU, a single echo crossing can last $\sim6$ months, the scale of an entire observing season. We therefore do not trust the estimate when $x_\star$ is too large, and such distant stars are in any case too faint. Combining Eqs.~\eqref{eq:dNdx-distant} and~\eqref{eq:Re-distant}, we can obtain the CDF for the closest encounter, shown in Fig.~\ref{fig:cdf-distant}.

For the source flux, we adopt the parametrization of Ref.~\cite{Perley:2017lwc},
\begin{equation} \label{eq:pb-flux}
    \log_{10} S/\text{Jy}=\sum_{i} a_i \left(\log_{10}\nu/\text{GHz}\right)^i,
\end{equation}
with the coefficients of Table~\ref{tab:flux-coeffs}. The fits are calibrated over 0.2--4~GHz for Cas~A and 0.05--12~GHz for Cyg~A; we extrapolate them across the full SKA band of 0.05--50~GHz, shown as the dotted segments in Fig.~\ref{fig:flux}. We neglect the secular fading of Cas~A, which is a small correction at the level of this estimate.

For the observation time, we assume that
\begin{equation}
    t_\text{obs}=\epsilon_\text{obs}~t_\text{echo}
\end{equation}
with efficiency $\epsilon_\text{obs}=0.5$, roughly corresponding to night-only observation. All remaining parameters are taken as in the solar case of Sec.~\ref{sec:sens-ska}, including a frequency resolution $\Delta\nu/\nu=10^{-6}$, polarization $N_\text{pol}=2$, the same $S_\text{tel}$, and $\text{S/N}=1$ as the sensitivity benchmark. When the sources are resolved, a similar resolution penalty is applied.

The sensitivity to axion star echoes of Cas~A and Cyg~A is shown, next to the Sun, in Fig.~\ref{fig:sens-distant}, for $p=0.001$, $0.1$, and $0.95$. The sensitivity of the Sun compared to the distant sources depends strongly on the observation probability. In the discovery regime with small $p$, the active Sun is better almost everywhere, mainly due to the higher flux. At $p=0.1$, the comparison is mixed only for QCD axion stars. At $p=0.95$, the distant sources are stronger for QCD and in high-mass regions of the ALP parameter space. This effect is consistent with the phase space scaling discussed in Sec.~\ref{sec:scaling}.

We emphasize that we have in this section included many optimistic assumptions for the distant source, with the main one being that the antipode would always be in the telescope FOV. No signal is accumulated while the antipode is outside the FOV, whereas the pointing requirement is much less stringent for the Sun. Even with the optimistic treatment, the distant sources are still worse off compared to the Sun in the discovery regime, which is the focus of this work. Therefore, for pointing telescopes, the Sun remains the more promising target for discovery.

\section{Discussion}
\label{sec:discussion}

In this section, we discuss more complicated effects that our treatment does not capture, ways in which our treatment can be improved, and how systematic variations in the inputs, such as the solar flux and the local axion star density, could impact our projections.

\subsection{Coherence and discovery}

In relation to previous proposals on detecting axion echoes such as Refs.~\cite{Ghosh:2020hgd,Sun:2021oqp,Buen-Abad:2021qvj}, the key difference of this work lies in the fact that axion stars are coherent bound states of axions. On larger (e.g., Milky Way halo) scales, axion stars are virialized, so the phase space distribution of individual axions is not very different from that of cold heavy dark matter. If we sample enough phase space during an observation campaign, the averaged echo flux would be the same as if the axion stars had been replaced with diffuse axions. An axion star can be viewed as gathering into a small region of real space axions that occupy nearly the same point in velocity space. However, the small-scale clumping in the phase space introduces Poisson fluctuations in the flux, and opens the possibility of \emph{discovery} at smaller couplings.

In the following, we consider further variations from our fiducial modeling that, when properly accounted for, would inject additional variance in the echo signal and lower the sensitivity floor at small probabilities.

\subsection{Solar flux variations}
\label{sec:solar-flux}

In the context of the discovery of a weak coupling, we care about the strongest possible stimulating source. In this work, we have used the flux of an active Sun that can last for an extended period of time \cite{ho2008solar}, but on the scale of seconds to hours, solar radio flux can rise above our fiducial by orders of magnitude due to flares and coronal mass ejections~\cite{nita2002peak, giersch2017solar}. Since the coupling sensitivity is directly related to the flux via $\gagg\propto S_{\odot,\nu}^{-1/2}$, the distribution of sensitivity (due to the randomness of the nearest axion star's distance) can be evaluated by convolving the distribution under the fiducial flux with the solar flux distribution. We do not fold in the latter, as the high-flux tail of the distribution is poorly constrained by the few recorded extreme events. For reference, the two strongest L-band bursts on record, $\sim1.7\times10^5$~sfu at 1.4~GHz in April 1973~\cite{giersch2017solar, castelli1973solar} and $\sim10^6$~sfu on December 6, 2006~\cite{cliver2011solar, gary2019cause}, exceed our fiducial of $\approx2\times10^3$~sfu by factors of $\approx80$ and $\approx450$, which would improve the instantaneous sensitivity by factors of $\approx9$ and $\approx20$. Moreover, since the axion star echo only samples a small patch of the solar disk (see Fig.~\ref{fig:sun-echo-simple}) and a burst is only localized in a small active region, the upper bound and variance of sensitivity might be further increased. The relatively short duration of the bursts will not hurt the sensitivity as much, since the signal-to-noise $\sim t_\text{obs}^{1/2}$ and the sensitivity limit $\gagg\sim t_\text{obs}^{-1/4}$. Archival data, such as that from the CHIME telescope, may still be worth digging into for time-delayed monochromatic echoes of solar activity despite the fact that it is only sensitive to excluded regions of the parameter space under our fiducial assumptions. We leave a more detailed treatment of the echoes of rare solar events for future work.

\subsection{Local axion star density}
\label{sec:overdensity}

Another source of variance in our expected echo signal distribution comes from the local axion star density. In our fiducial analysis, we take the axion star number density to be the mean Milky Way halo density expected at Earth's position. However, on the distance scale of the nearest observable axion star, the local density can differ. Axion stars form within axion minihalos, whose cosmological mass function can be estimated from hierarchical merger history of miniclusters~\cite{Chang:2024fol,Xiao:2021nkb,Fox:2023xgx}. Mapping this onto a present-day density in the solar neighborhood depends on the tidal survivability of minihalos and axion stars~\cite{Kavanagh:2020gcy,Shen:2022ltx,OHare:2023rtm}, which can be uncertain on the scales of AU to kpc. If a minihalo happens to overlap with the solar system, the local axion (star) density can be greatly increased, leading to a chance at better sensitivity. Since an $\mathcal O(1)$ fraction of axion dark matter is expected to be in axion stars, such a minihalo is essentially a cluster of axion stars, and its characteristic density would provide a natural scale for the overdensity. Given its modeling uncertainty, we do not in our fiducial analysis marginalize over the overdensity $\delta_\star$. For illustration, at $1+\delta_\star=10^4$, the distance needed to probe the KSVZ band for QCD axion stars is reached with $\mathcal{O}(1)$ probability. A mechanism that boosts structures on the minicluster level would therefore open up possibilities of even better sensitivity than our fiducial analysis.

\subsection{Best-case scenarios}
\label{sec:best-case}

We now ask the following question: how deep can the sensitivity reach under our current assumptions, namely the fiducial active Sun flux and mean local axion star density? (A stronger solar activity or a local overdensity would further improve it, as we previously commented, but as these scenarios are difficult to quantify, we do not consider them here.) The best case scenario occurs when an axion star is very close to the Earth, deep within the focused range, where the geometry of Fig.~\ref{fig:sun-echo-simple} essentially applies. The echo flux grows as the distance to the star shrinks; however, this improvement stops once the echo image fills either the telescope FOV or the solar disk, whichever is smaller. This sets the best distance $x_\text{best}=2R_\star/\min(\theta_\odot,\theta_\text{FOV})$. We consider only SKA, the most sensitive instrument, as a large FOV here does not benefit us.

\begin{figure}[ht]
    \centering
    \includegraphics[width=\linewidth]{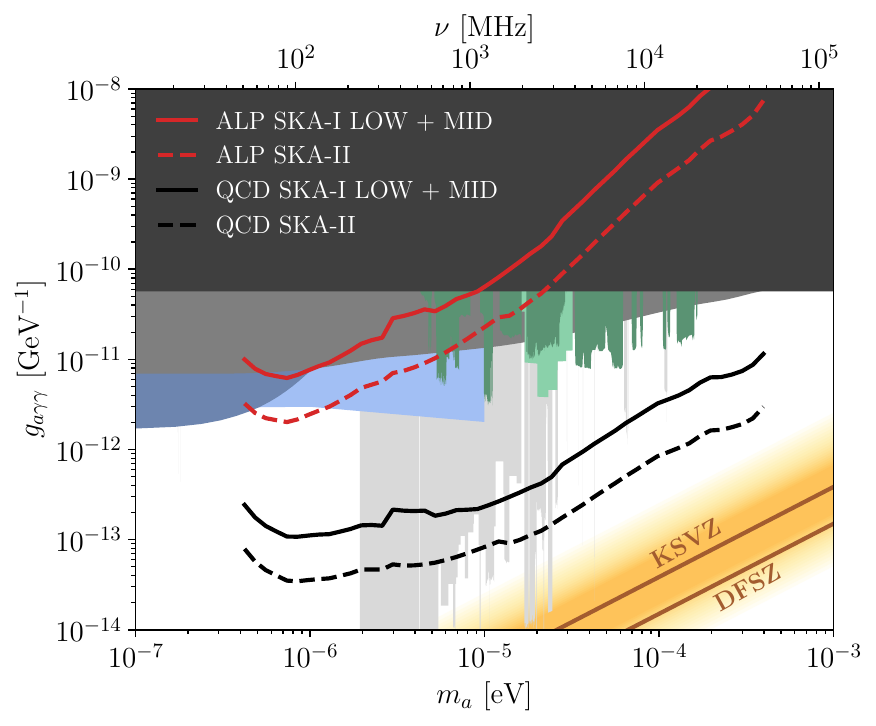}
    \caption{\textbf{Best-case SKA sensitivity}, for an axion star at $x_\text{best}$, where the echo image fills the solar disk or the SKA FOV, whichever is smaller. The best case is independent of $f_\star$, which only sets its probability (see text).}
    \label{fig:sens-best}
\end{figure}

The best case sensitivity is shown in Fig.~\ref{fig:sens-best}. Notably for QCD axion stars, the sensitivity can reach $\gagg\approx6\times10^{-14}~\text{GeV}^{-1}$ at $m_a\approx1~\mu$eV, while still $\sim2$ orders of magnitude above the KSVZ line. The best case, however, occurs only with a small probability under our fiducial assumptions. Over a 10-year campaign, the expected number of axion stars within $x_\text{best}$ of the Earth is $\approx(1\text{--}3)\times10^{-3}$ for ALPs, roughly independent of $m_a$. The best case is thus already reached by the $p=0.001$ curves of Fig.~\ref{fig:sens-ska-alp}. For the QCD axion, $x_\text{best}\approx0.1$--$3$~AU, and the probability is $\lesssim10^{-6}$ across the SKA band, even for $f_\star=0.1$. We note that for $m_a\gtrsim1.5~\mu$eV, $x_\text{best}<1$~AU, where our approximation might start deviating from the truth. Unless a solar storm and/or a local overdensity raise these probabilities, the best case for QCD axions remains a remote possibility.

\subsection{Surveying}

In our fiducial projection for SKA, we have assumed a single pointing (at a fixed angle to, or on) the solar antipode each night. When the expected nearest axion star is outside of the focused range, the observable phase space grows with more area covered, and the scaling of sensitivity favors more independent pointings (see Sec.~\ref{sec:scaling}). An SKA survey that quickly covers the sky near or around the antisolar point, instead of tracking it, may therefore improve the sensitivity at large $p$ for ALPs, and most $p$ for QCD axions. We have ignored this potential boost in sensitivity in our fiducial analysis due to the difficulty of modeling an actual surveying campaign. In an observation proposal, or analysis of archival data, a survey involving tiling of many pointings can lead to better overall sensitivity.

\section{Conclusions}
\label{sec:conclusion}

If a sizable fraction of axion dark matter is bound into axion stars, the Sun becomes a compelling source of stimulating radiation for axion echo searches. While the velocity dispersion of virialized dark matter defocuses the solar echo of diffuse axions, the axions within a star share nearly the same velocity, so the echo remains collimated and is merely displaced by the star's bulk motion. The resulting signal is a narrow radio line near the antisolar direction, lasting several hours as the Earth crosses the echo intercept region.

Because the echo flux is dominated by the nearest observable axion star, we have framed our projections in terms of the probability $p$ that a sufficiently nearby star lies within the sampled phase space. In the discovery regime of small $p$, SKA could reach $\gagg\sim10^{-12}~\text{GeV}^{-1}$ near $m_a\sim\mu$eV for both ALP and QCD axion stars, while the same search yields only weak constraints at $p=0.95$. The optimal observing strategy depends on where the characteristic distance falls relative to the focused range $x_f$: within it, the full velocity space is accessible and depth is what matters, whereas beyond it the figure of merit grows as $\Omega_\text{FOV}^2$, favoring wide-field instruments. Consequently, drift scan telescopes such as CHIME and CHORD are competitive when axion stars are rare. Distant sources such as Cas~A and Cyg~A can also overtake the Sun for limit-setting, although the Sun remains the more promising target for discovery.

There are several effects omitted from our fiducial treatment that would only lead to more sensitivity to an axion star echo. These effects include solar radio bursts exceeding our fiducial flux by orders of magnitude, a local overdensity of axion stars from a surviving minihalo, and survey strategies that tile the region around the antisolar point. Gravitational focusing by the Sun and repeated observations following an initial detection may further improve the prospects. A detection would be distinctive, appearing as a monochromatic transient offset from the antisolar point, and would constitute direct evidence of axion substructure in the solar neighborhood. Archival data from wide-field instruments that transit the antisolar region nightly, such as CHIME, offer a near-term testbed for search pipelines and for echoes of rare solar events, ahead of dedicated campaigns with the SKA.

\section*{Acknowledgments}
We thank David Curtin and Sergey Sibiryakov for useful discussion about the project. YS acknowledges support from a Trottier Space Institute Fellowship at McGill. YS and KS acknowledge support from an NSERC Subatomic Physics Discovery Grant, the Canada Research Chairs program, and the
CIFAR Global Scholars program. HX is supported by the DOE Grant DE-SC0026297.

The code and data required to reproduce all numerical figures in this work are available at \url{https://github.com/yitiansun/axion-star-echo}. Claude Code with Claude Fable 5, Opus 5, and Sonnet 5 \cite{anthropic_claude} was used to edit code and identify grammatical and expository issues in the manuscript. All text and code were reviewed by the authors, who take full responsibility for the work. This work made use of \texttt{Astropy} \cite{2022ApJ...935..167A}, \texttt{Numpy} \cite{Harris_2020}, \texttt{Scipy} \cite{Virtanen_2020}, \texttt{Matplotlib} \cite{4160265}, and \texttt{Jax} \cite{jax2018github}.

\appendix

\section{SKA sensitivity for off-antipode pointings}
\label{app:sens-pointing}

\begin{figure*}[ht]
    \centering
    \includegraphics[width=\textwidth]{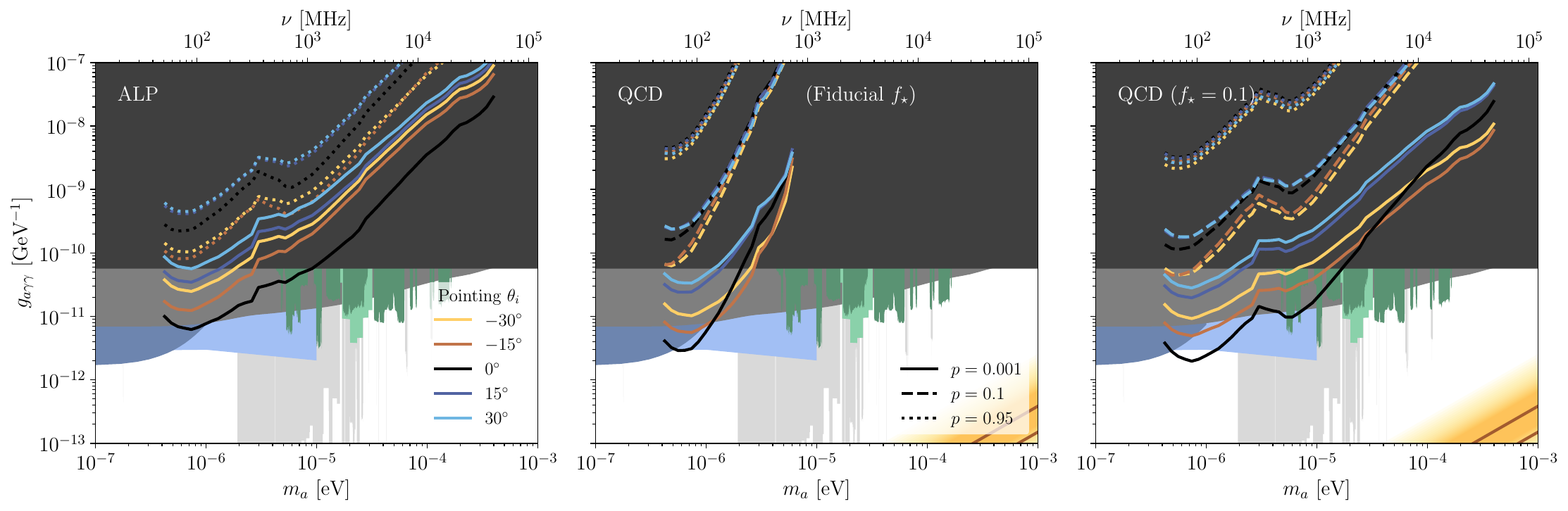}
    \caption{\textbf{SKA-I sensitivity projection at different pointings.} Same as Figs.~\ref{fig:sens-ska-alp} and~\ref{fig:sens-ska-qcd}, for pointings offset from the solar antipode by $\theta_i$, at $p=0.001$, $0.1$, and $0.95$. The shaded existing limits are the same as in Fig.~\ref{fig:sens-ska-alp}. See text for details.}
    \label{fig:sens-ska-thetai}
\end{figure*}

Fig.~\ref{fig:sens-ska-thetai} shows the SKA-I sensitivity for pointing at a consistent offset from the solar antipode by $\theta_i=\pm15^\circ$ and $\pm30^\circ$ along the bulk velocity direction (see Sec.~\ref{sec:pointing}). At small $p$ for ALPs, pointing at the antipode gives the best reach, as the nearest observable axion star lies within the focused range. For cases where the axion star is expected to lie outside the range (i.e. large $p$ and for some QCD axion configurations), pointing against the bulk velocity ($\theta_i<0$, warm color) can be favored by up to half an order of magnitude, as they compensate the image shift of more distant axion stars (see discussion around Fig.~\ref{fig:distance-cdf}).

\section{CHORD sensitivity for zenith pointing}
\label{app:chord-zenith}

\begin{figure*}[ht]
    \centering
    \includegraphics[width=\textwidth]{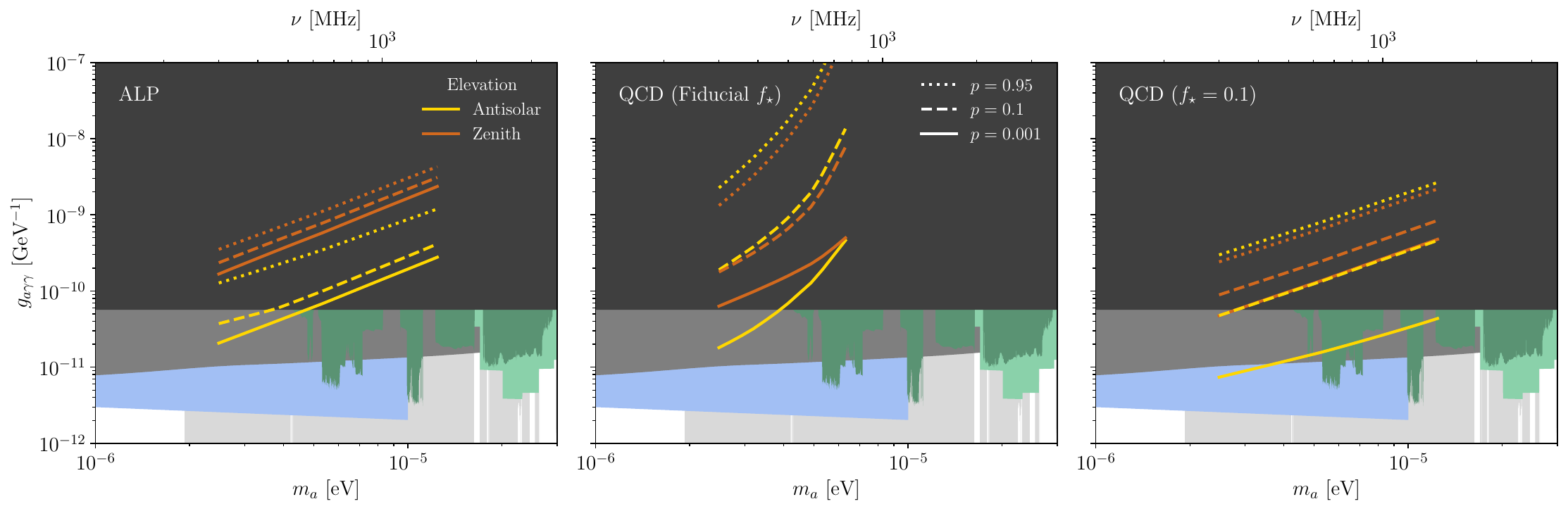}
    \caption{\textbf{CHORD sensitivity for antisolar and zenith elevations.} CHORD tracking the solar antipode declination versus pointed at the zenith, at $p=0.001$, $0.1$, and $0.95$. The shaded existing limits are the same as in Fig.~\ref{fig:sens-ska-alp}. See text for details.}
    \label{fig:sens-chord-zenith}
\end{figure*}

Fig.~\ref{fig:sens-chord-zenith} compares CHORD's sensitivity for an elevation tracking the solar antipode versus an elevation at the zenith throughout the campaign. In general, the tracking elevation is favored. However, the order is slightly inverted at $p=0.95$, for QCD axions with $f_\star=0.1$. This could be due to the image shift by axion star bulk velocity, or our great circle scan area approximation being more conservative for declinations away from the zenith (see Sec.~\ref{sec:drift-scan}). Since the inversion occurs in a region already excluded by many axion experiments such as CAST, we leave a more careful calculation of the drift scan phase space for future studies and dedicated search proposals.

\section{Radio flux densities of Cas~A and Cyg~A}
\label{app:flux-coeffs}
Flux densities of Cas~A and Cyg~A used in Sec.~\ref{sec:distant-sources} follow Eq.~\eqref{eq:pb-flux} from Ref.~\cite{Perley:2017lwc}, whose coefficients we collect in Table~\ref{tab:flux-coeffs}.

\begin{table}[!ht]
    \centering
    \setlength{\tabcolsep}{10pt}
    \begin{tabular}{lrr}
        \hline\hline
                  & Cas~A      & Cyg~A     \\
        \hline
        $a_0$     & $3.3584$   & $3.3498$  \\
        $a_1$     & $-0.7518$  & $-1.0022$ \\
        $a_2$     & $-0.0347$  & $-0.2246$ \\
        $a_3$     & $-0.0705$  & $0.0227$  \\
        $a_4$     & $0$        & $0.0425$  \\
        \hline\hline
    \end{tabular}
    \caption{Flux density coefficients of Cas~A and Cyg~A, from Table~6 of Ref.~\cite{Perley:2017lwc}. See Eq.~\eqref{eq:pb-flux}.}
    \label{tab:flux-coeffs}
\end{table}

\bibliography{ref}
\end{document}